\documentclass[10pt,twocolumn]{article}
\usepackage[letterpaper,margin=0.72in,columnsep=0.25in]{geometry}
\usepackage[T1]{fontenc}
\usepackage{mathptmx}
\usepackage{amsmath,amssymb}
\usepackage{graphicx}
\usepackage{booktabs}
\usepackage{array}
\usepackage[numbers,sort&compress]{natbib}
\usepackage{xcolor}
\usepackage[colorlinks=true,linkcolor=blue!50!black,citecolor=blue!50!black,urlcolor=blue!50!black]{hyperref}
\usepackage{microtype}
\usepackage{caption}
\newcommand{\es}{\varepsilon_s}
\newcommand{\bBtwo}{\beta_{B_2}}
\newcommand{\kT}{k_BT}

\title{\Large\bf Condensation and order of nucleosome core particles are set by different contacts:\\ a lattice model with histone-mark mixtures}
\author{Ramanand Singh Yadav$^{1}$, Bijaya Pathak$^{2}$, and Akshay Chauhan$^{3,*}$\\[4pt]
\normalsize $^{1}$Department of Chemical and Biological Physics, Weizmann Institute of Science, Rehovot 7610001, Israel\\
\normalsize $^{2}$Institute of Atomic and Molecular Sciences, Academia Sinica, Taipei 10617, Taiwan\\
\normalsize $^{3}$Department of Chemistry, Indian Institute of Science Education and Research (IISER) Pune,\\
\normalsize Dr.~Homi Bhabha Road, Pashan, Pune 411008, Maharashtra, India\\[2pt]
\normalsize $^{*}$Corresponding author: \href{mailto:akshay.statmech@gmail.com}{akshay.statmech@gmail.com}}
\date{\normalsize Preprint}

\begin{document}
\twocolumn[
\begin{@twocolumnfalse}
\maketitle
\vspace{-1.5em}
\begin{abstract}
\noindent
Nucleosome core particles (NCPs) attract each other by face-to-face stacking, through the H4 tail and acidic patch, and non-specifically through their DNA; histone marks act differently on the two. We study a two-dimensional lattice model of free NCPs, hexagons with two stacking and four rim faces and three contact energies (stacking $\es$, rim--rim $\lambda\es$, disc--rim $x\lambda\es$), with exactly validated Monte Carlo moves. With a disc--rim contact ($x>0$), maps that form columns condense into a liquid-like condensate and later order into a columnar crystal; $(\lambda,x)=(1,1)$ and $(2,1)$ condense and stay disordered. The orientation-averaged second virial coefficient predicts condensation without parameters; ordering, a threshold-defined onset, lags it 1.1--3.3-fold in $\es/\kT$ on cooling and is not captured by mean field. On one host map, where cooling and heating ramps locate ordering within 1.2\%, a stacking-weakened (H4K16ac-like) minority leaves condensation unchanged but delays ordering, is depleted 2--3-fold from the liquid and about 20-fold from the crystal bulk, and after ordering adsorbs at the crystal surface, with partition coefficients predicted without fitting. Against published condensability of 112 defined nucleosomes, pooled at 1\% in unmodified nucleosomes and condensed by polyamines, cobalt hexammine or PEG, we predict combined-mark from single-mark effects: with the same readout, contact-resolved assignments improve modestly on a uniform-site baseline (RMSE 0.28--0.33 vs 0.35), mainly through three hyperacetylated constructs. Within the model, H4-tail acetylation can act through stacking alone only in columnar-like condensates, and H2A.Z must lose more non-specific attraction than it gains in stacking; an H2A.Z-fitted minority is depleted 1.4--1.6-fold from the liquid.
\end{abstract}
\vspace{1.2em}
\end{@twocolumnfalse}
]

\section{Introduction}
\label{sec:intro}
The nucleosome core particle (NCP), 147 base pairs of DNA wrapped around a histone octamer~\cite{Luger1997}, is a flat, charged disc. Two NCPs stack face to face through a specific contact: the basic stretch of the histone H4 N-terminal tail (residues 14--19 for array compaction~\cite{Dorigo2003}) binds the acidic patch formed by H2A and H2B on the neighbouring particle~\cite{Chen2017,Kalashnikova2013}. In addition, NCPs attract each other non-specifically through their DNA when cations screen or bridge its charge. Concentrated free NCPs stack into columns that order into lamello-columnar, hexagonal and orthorhombic columnar phases depending on monovalent salt and osmotic pressure~\cite{Mangenot2003}, and NCPs aggregated by multivalent cations form mainly hexagonal columnar phases whose long-range order is lost on H4-tail acetylation, acidic-patch neutralisation or removal of the H3 and H2B tails~\cite{Berezhnoy2016}.

Histone marks act on these two kinds of contact differently. In 12-mer nucleosome arrays, acetylation of H4K16 abolishes Mg$^{2+}$-dependent folding, the same defect as deletion of the H4 tail, and shifts inter-array self-association to higher Mg$^{2+}$ (2.5--3.0 instead of 1.5--2.0\,mM)~\cite{ShogrenKnaak2006}; inter-array association of fully acetylated arrays has also been reported to be largely insensitive to the position or nature of the H4-tail charge modification~\cite{Allahverdi2011}. The variant H2A.Z, conversely, facilitates intramolecular folding of arrays but makes them oligomerise less readily~\cite{Fan2002}. Folding of arrays relies on stacking, whereas association between arrays reflects the overall attraction; the experiments therefore suggest that marks can change \emph{how} nucleosomes order without changing \emph{whether} they condense, and vice versa.

The strength of the stacking contact itself is disputed. Magnetic-tweezers unfolding of 25-nucleosome arrays gave a stacking free energy of $13.8\pm0.5\,\kT$~\cite{Kruithof2009}; a DNA-origami force spectrometer gave a much shallower well of about $2.7\,\kT$~\cite{Funke2016}, consistent with coarse-grained free-energy landscapes~\cite{Moller2019}; and explicit-ion modelling predicts about $9\,\kT$ under physiological conditions and attributes the spread to ionic conditions~\cite{LinZhang2024}.

Anisotropic NCP pair potentials~\cite{Cinacchi2007,FanKorolev2013}, bottom-up models that reproduce the lamello-columnar and hexagonal columnar phases of NCPs with multivalent cations~\cite{Sun2024}, and multiscale models of chromatin condensates~\cite{Farr2021,Zhou2025} already exist; reproducing NCP phases is not the aim here. Lattice polymer models with epigenetic marks address the organisation of whole chromatin fibres~\cite{Michieletto2016}. We have not found a model in which stacking and non-specific attraction are separate parameters, which is small enough to validate exactly, and in which the temperatures of condensation and ordering are predicted from the contact energies and mixtures of marked and unmarked nucleosomes are studied. Mixtures are the main open question: demixing of acetylated from unmodified chromatin has been observed only with the multivalent reader BRD4~\cite{Gibson2019}, and demixing of H3K9me3 from unmodified chromatin only with HP1a~\cite{Brennan2026}. Intrinsic, reader-free sorting of nucleosomes has been reported by DNA sequence~\cite{Nishikawa2013} and by linker length~\cite{Ernst2026}, native nucleosomes condense to different extents according to their genomic compartment, and in the same study a library of defined marked nucleosomes, spiked as a pool at 1\% (v/v) into unmodified nucleosomes, was condensed with polyamines, cobalt hexammine, PEG or HP1$\alpha$~\cite{Park2025}. That measurement is the partitioning of a dilute marked minority between condensate and solution.

Here we use the lattice model of particles with orientation-dependent face--face interactions introduced by Koehler, Ronceray and Lenz~\cite{Koehler2024}, with a contact map chosen to represent a side view of an NCP. Our questions are: (i) which states free NCPs form as the stacking energy, the non-specific attraction and the density change; (ii) which quantities predict the condensation and ordering temperatures; (iii) where a minority of stacking-weakened or stacking-enhanced particles goes; and (iv) how the resulting partition coefficients compare with the condensability measurements of Ref.~\cite{Park2025} (Sec.~\ref{sec:experiment}). The predictors and the Monte Carlo code were first benchmarked on random interaction maps (Appendix~\ref{app:randommaps}).

\section{Model and methods}
\label{sec:model}

\paragraph{Lattice and particles.}
$N=500$ hexagonal particles occupy sites of a periodic $L\times L$ triangular lattice; each has one of six orientations $\varphi$. A particle exposes face $a=(d-\varphi)\bmod 6$ in lattice direction $d$, and the bond between neighbours $i$ and $j$ along $d$ has energy $J_{ab}$ with $a=(d-\varphi_i)\bmod6$ and $b=(d+3-\varphi_j)\bmod6$; empty sites do not interact~\cite{Koehler2024}. We use $L=75$ ($\phi=N/L^2=0.089$) and $L=50$ ($\phi=0.20$).

\begin{figure*}[t]
\centering
\includegraphics[width=\textwidth]{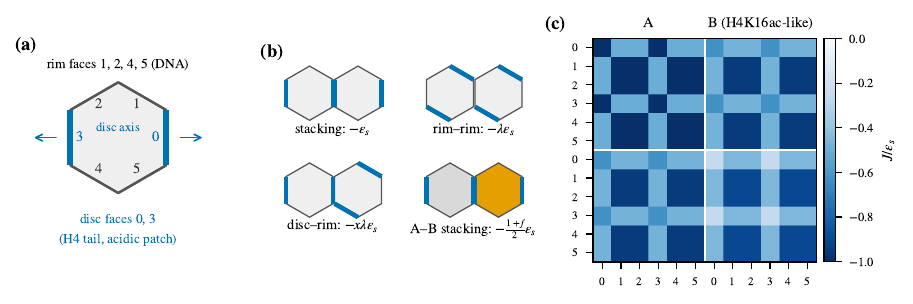}
\caption{\label{fig:model}Model. (a)~One NCP seen from the side: disc faces 0 and 3 (blue; H4 tail and acidic patch) define the disc axis; faces 1, 2, 4, 5 are the rim (DNA). (b)~Contact types and energies, Eq.~\eqref{eq:J}, and the mixture cross term for stacking between an unmarked (A, grey) and a marked particle (B, orange). (c)~Full $12\times12$ interaction matrix for A $=(\lambda,x)=(1,0.5)$ and H4K16ac-like B, rows and columns ordered by species and face.}
\end{figure*}

\paragraph{NCP contact map.}
Faces 0 and 3 are the two disc faces; faces 1, 2, 4 and 5 are the rim (Fig.~\ref{fig:model}). In units of the stacking energy $\es$,
\begin{equation}
\begin{aligned}
J_{03}=J_{00}=J_{33}&=-1 &&\text{(stacking)},\\
J_{rr'}&=-\lambda &&\text{(rim--rim)},\\
J_{dr}&=-x\lambda &&\text{(disc--rim)},
\end{aligned}
\label{eq:J}
\end{equation}
for disc faces $d\in\{0,3\}$ and rim faces $r,r'\in\{1,2,4,5\}$. Flipped (F--F, B--B) and unflipped (F--B) stacking have equal energy, i.e.\ the two disc faces are treated as equivalent. $\lambda>0$ represents rim attraction mediated by multivalent cations, $\lambda<0$ rim repulsion at low monovalent salt, and $x$ an orientation-blind contact between a disc face and DNA. Because the Boltzmann weights depend only on $\beta J$, the inverse temperature in these units is $\beta=\es/\kT$: the temperature axis of every scan below is directly the stacking energy in units of $\kT$. We scanned $\lambda\in\{-0.5,-0.2,0,0.2,0.5,1,2\}$ at $x=0$, and $\lambda\in\{0.5,1,2\}$ at $x\in\{0.5,1\}$.

\paragraph{Ground states.}
The lowest energy per particle over all periodic configurations with up to seven sites per cell~\cite{HartForcade2008} is, for $\lambda>0$ and $x\le0.5$ (and for $\lambda=0.5$, $x=1$), the columnar crystal: all particles in one orientation, every disc face stacked and every rim face in a rim contact, $e=-(1+2\lambda)$. For $\lambda\le0$ it is isolated columns, $e=-1$. The map $(\lambda,x)=(1,1)$ has all 36 face pairs equal to $-1$, i.e.\ it is the isotropic lattice gas; for $(2,1)$ a configuration with every disc face against a rim face ($e=-6$) beats the columnar crystal ($e=-5$).

\paragraph{Marks and mixtures.}
A mark is represented by scaling the stacking entries by $f$ and the rim and disc--rim entries by $r$. H4K16ac-like particles have $(f,r)=(0.25,0.9)$; these magnitudes are illustrative, and only their direction is taken from experiment~\cite{ShogrenKnaak2006,Allahverdi2011}. H2A.Z-like particles have $(f,r)=(1.5,0.65)$: the stacking enhancement follows the direction suggested by array folding~\cite{Fan2002}, and the rim scale is fitted to the measured condensability of H2A.Z nucleosomes~\cite{Park2025}, the centre of the range $r=0.57$--$0.73$ that reproduces it at $f=1.5$ (Sec.~\ref{sec:experiment}). The H2A.Z-like partitioning is therefore not an independent prediction of that measurement. Sec.~\ref{sec:experiment} compares both marks with condensability measurements. Each stacking contact contains two tail-to-patch interactions, one in each direction; if a mark removes or strengthens a particle's tail contribution, the cross contact keeps the other half, so that $J^{AB}_{\rm stack}=-(1+f)/2$. With rim cross terms set to the arithmetic mean, $J^{AB}=(J^{AA}+J^{BB})/2$ entry by entry [Fig.~\ref{fig:model}(c)]. This rule contains no demixing energy, so separation of the species into distinct domains cannot occur for energetic reasons; partitioning can still arise, from the different contacts the two species can make in each phase. Equivalently, for fixed positions and orientations the energy is linear in the species labels,
\begin{equation}
\mathcal{E}=\mathcal{E}_{AA}+\sum_i n_ih_i,\qquad h_i=\frac12\sum_{j\in{\rm nb}(i)}\left(J^{BB}-J^{AA}\right)_{a_{ij}b_{ij}},
\label{eq:linear}
\end{equation}
where $\mathcal{E}_{AA}$ is the energy with every particle relabelled A, $n_i=1$ if particle $i$ is B and 0 otherwise, and $a_{ij}$, $b_{ij}$ are the faces of $i$ and of its occupied neighbour $j$ on their common bond. B particles therefore interact with each other only through the positions and orientations of the particles around them. The unmarked species A is the map $(\lambda,x)=(1,0.5)$; B is present at $x_B=N_B/N\in\{0.1,0.25\}$.

\paragraph{Monte Carlo.}
Moves are single-particle rotations, teleports of a particle to a random empty site, and cluster swaps and rotations of hexagonal regions (probability $\tau=0.05$), with Metropolis acceptance~\cite{Koehler2024}. In mixtures, an identity swap exchanges the species labels of a random A and a random B particle (probability $p_x=0.05$). All move kernels were checked for exact stationarity on every state of small systems (relative flow error $\le1.7\times10^{-14}$), against exact enumeration of energy and contact distributions, with negative controls that must and do fail, and, for the mixture code, for bit-identical trajectories with the single-species code when no B particle is present (Appendix~\ref{app:validation}).

\paragraph{Protocols.}
Each condition is a cooling ramp from a random configuration over 53--65 values of $\beta$ (40 geometric points over the window spanned by the predictions below, i.e.\ steps of 4.8--8.7\% in $\beta$, plus coarse tails from $\beta=0.02$ to $17$--$21$), with $5+5$ blocks of $7200N$ attempted moves (7200 sweeps; one sweep is $N$ attempted moves) per $\beta$ for equilibration and production and five snapshots per point; three independent repeats. Heating ramps visit the same grid in reverse with the same sweeps per point, starting from the columnar crystal at the end of the cooling ramp of the same repeat; they were run for the host map $(\lambda,x)=(1,0.5)$ of the mixtures at both densities and for one mixture (H4K16ac-like B, $x_B=0.25$, $\phi=0.089$), and give the ordering and condensation points within one grid step of cooling (Table~\ref{tab:cond}, Sec.~\ref{sec:mixtures}); for the other maps the ordering points are located on cooling only. The single-species scans comprise 42 ramps ($x=0$) and 36 ramps ($x>0$), the mixtures 24 ramps, a size check at $N=2000$ ($L=150$) 3 ramps and the heating ramps 9 more. A test at fixed $\beta$ of the widest window, $(\lambda,x)=(0.5,1)$ at $\phi=0.089$, adds 36 runs (Appendix~\ref{app:eqtest}).

\paragraph{Observables and state labels.}
Per snapshot we record the fraction of particles in columns (connected runs of $\ge2$ stacked particles), the stack fraction (disc faces in a stacking contact), the fraction of particles with all six neighbouring sites occupied, and the axis order, i.e.\ the fraction of particles in columns whose disc axis ($\varphi\bmod3$) is the most common one. States are assigned to the repeat means of these quantities at each $\beta$. A $\beta$ point is \emph{condensed} if at least $20\%$ of particles have six occupied neighbours. The axis order is evaluated only where at least $5\%$ of particles are in columns. Condensed points with axis order $\ge0.9$ are a \emph{columnar crystal}; those with axis order $<0.6$, or with fewer than $5\%$ of particles in columns, a \emph{disordered condensate}; and those in between \emph{transition} (coexistence). Points that are not condensed are \emph{columns} if at least half the particles are in columns and \emph{dispersed} otherwise. The thresholds were set on two exploratory ramps. The $5\%$ condition matters only for the stacking-free map $(\lambda,x)=(2,1)$: in all other ramps every point labelled columnar crystal or transition has at least $58\%$ of particles in columns, ramp by ramp, so any threshold between $2\%$ and $58\%$ gives identical labels. $\beta_{\rm cond}$, $\beta_{\rm cols}$ and $\beta_{\rm axis}$ are the values of $\beta$ at which the repeat-mean curves cross $20\%$ of particles with six occupied neighbours, half the particles in columns, and axis order $0.9$ (last upward crossing), interpolated linearly in $\ln\beta$.

\paragraph{Site classes and composition.}
Two neighbouring particles are bonded if their contact energy is negative; in all maps used here every contact is a bond, so the bonded clusters are the connected components of occupied nearest-neighbour sites (periodic boundaries). Let $z_i$ be the number of occupied neighbour sites of particle $i$. The condensate is the set of clusters with at least 50 particles; \emph{bulk} particles are condensate particles with $z_i=6$, \emph{surface} particles are condensate particles with $1\le z_i\le5$, and \emph{gas} particles are all others. For the partition coefficient $K$ the condensate is the largest cluster alone (bulk: its particles with $z_i=6$; gas: all particles outside it); the two definitions differ only at the onset of condensation, in $1.3\%$ of the condensed-state snapshots of the mixtures, where two or three clusters of at least 50 particles coexist. With $n_X^c$ the number of particles of species $X\in\{A,B\}$ in class $c$ and $y_c=n_B^c/(n_A^c+n_B^c)$ the B fraction of class $c$, the partition coefficient of B between bulk and gas, the surface-to-bulk odds ratio, the per-site surface excess and the fraction of all B on the condensate surface are
\begin{gather}
K=\frac{n_B^{\rm bulk}/n_A^{\rm bulk}}{n_B^{\rm gas}/n_A^{\rm gas}},\qquad
E=\frac{n_B^{\rm surf}/n_A^{\rm surf}}{n_B^{\rm bulk}/n_A^{\rm bulk}}=\frac{y_{\rm surf}/(1-y_{\rm surf})}{y_{\rm bulk}/(1-y_{\rm bulk})},\label{eq:KE}\\
\Gamma=y_{\rm surf}-y_{\rm bulk},\qquad q_B=n_B^{\rm surf}/N_B.\label{eq:Gamma}
\end{gather}
Counts are summed over the five snapshots and three repeats of a $\beta$ point before the ratios are formed; $K$ is reported where there are on average at least 10 gas A particles per snapshot.

\section{Predictors}
\label{sec:predictors}

\paragraph{Second virial coefficient.}
With orientations uniformly distributed, the second virial coefficient of the lattice model in units of the site volume is
\begin{equation}
b_2(\beta)=1+6\left(1-e^{u(\beta)}\right),\qquad e^{u(\beta)}=\frac1{36}\sum_{a,b}e^{-\beta J_{ab}}.
\label{eq:b2}
\end{equation}
For the isotropic lattice gas ($J_{ab}=\varepsilon$), $u=\beta|\varepsilon|$ and the exact triangular-lattice condensation is known~\cite{Potts1952}. Matching $b_2$ to the isotropic lattice gas at the same density, i.e.\ an extended law of corresponding states~\cite{NoroFrenkel2000,Vliegenthart2000}, gives the zero-parameter condensation estimate $\bBtwo$ defined by $u(\bBtwo)=p_{1/2}(\phi)/3$, where $p_{1/2}(\phi)$ is the value of $3\beta|\varepsilon|$ at which half the particles of the isotropic lattice gas are condensed. On random maps this criterion predicts condensation of liquid-like condensates but misses crystals by a median 11--17\%, with an error that tracks how much of the strongest-contact energy a crystal can realise (Appendix~\ref{app:randommaps})~\cite{FoffiSciortino2007,HaxtonWhitelam2012}.

\paragraph{Tiling route.}
The second estimate divides the ground-state energy per particle, $e_{\rm tile}$, by a Trouton-like condensation entropy calibrated on random maps (Appendix~\ref{app:randommaps}): $\beta_{\rm tile}=[B\ln(1/\phi)+C]/[s(N)|e_{\rm tile}|]$ with $B=0.927$, $C=2.951$ and the surface factor $s(500)=0.948$.

\paragraph{Columns.}
For particles that interact only by stacking, the ideal (isodesmic) aggregation of columns along the three lattice axes gives half the particles in columns of length $\ge2$ at
\begin{equation}
\beta_{\rm 1D}=\ln\!\frac{6\,(1-2^{-1/2})}{\phi}=\ln\frac{1.757}{\phi},
\label{eq:1d}
\end{equation}
i.e.\ $\beta_{\rm 1D}=2.98$ at $\phi=0.089$ and $2.17$ at $\phi=0.20$.

\paragraph{Partition coefficients.}
Three zero-parameter estimates of $K$, Eq.~\eqref{eq:KE}, for dilute B treat the environment of a B particle at three levels. (i)~Uncorrelated mean field: the six neighbours are independent A particles of random relative orientation,
\begin{equation}
K_{\rm MF}=\left[\langle e^{-\beta J^{AB}_{ab}}\rangle_{ab}\big/\langle e^{-\beta J^{AA}_{ab}}\rangle_{ab}\right]^6,
\label{eq:Kmf}
\end{equation}
with averages over the 36 face pairs $(a,b)$; it neglects excluded volume and all correlations, and is the natural estimate for the liquid. (ii)~Ideal lattice: B replaces one A particle of the perfect columnar crystal, with all six orientations allowed,
\begin{equation}
K_{\rm cr}=\sum_\psi e^{-\beta\Delta_B(\psi)}\Big/\sum_\varphi e^{-\beta\Delta_A(\varphi)},
\label{eq:Kcr}
\end{equation}
where $\Delta$ is the change of the six bond energies; it neglects the thermal disorder of the crystal. (iii)~Exact thermal environment: the Widom identity change~\cite{Widom1963} on equilibrium configurations of pure A. For an A particle $i$ with orientation $\varphi_i$, let $e_X(\psi)$ be the energy of its six bonds if it were of species $X\in\{A,B\}$ with orientation $\psi$, its neighbours unchanged, and
\begin{equation}
w_i\equiv\frac{\nu_i}{\delta_i}=\frac{\sum_{\psi}e^{-\beta[e_B(\psi)-e_A(\varphi_i)]}}{\sum_{\psi}e^{-\beta[e_A(\psi)-e_A(\varphi_i)]}}.
\label{eq:widom}
\end{equation}
Taken over the sites of class $c$ in all stored configurations at one $\beta$, both $K_c=\sum_{i\in c}\nu_i/\sum_{i\in c}\delta_i$ and the average $\langle w\rangle_c$ estimate without approximation the ratio $Z(\text{B at a class-}c\text{ site})/Z(\text{A at a class-}c\text{ site})$ for a single B, relative to the ideal monomer gas, including thermal disorder and every correlation of the A environment. We use $K_{\rm Widom}=K_{\rm bulk}$ for the partition coefficient, and the per-site form for the dilute surface-to-bulk odds ratio,
\begin{equation}
E_{\rm pred}=\langle w\rangle_{\rm surf}/\langle w\rangle_{\rm bulk},
\label{eq:Epred}
\end{equation}
because single thermally excited surface sites make the summed form noisy in the cold crystal.

\paragraph{Finite surface capacity.}
Equation~\eqref{eq:Epred} holds for a single B. When B fills a class of sites, the sites can be treated as independent two-state systems, as Eq.~\eqref{eq:linear} makes them for fixed positions and orientations. With the Widom weights as site weights, the B fraction of class $c$ at B fugacity $\zeta$ is $y_c(\zeta)=\langle \zeta w/(1+\zeta w)\rangle_c$ (Fermi--Dirac, or Langmuir, occupation). Fixing $\zeta$ by the measured bulk fraction, $y_{\rm bulk}(\zeta)=y_{\rm bulk}$, gives
\begin{equation}
E_{\rm FD}=\frac{y_{\rm surf}(\zeta)/[1-y_{\rm surf}(\zeta)]}{y_{\rm bulk}/(1-y_{\rm bulk})},
\label{eq:EFD}
\end{equation}
which reduces to $E_{\rm pred}$ when the surface sites are dilute and falls below it when the sites that carry most of $\langle w\rangle_{\rm surf}$ are filled.

\section{Results}
\label{sec:results}

\subsection{Columns, liquid-like condensate and columnar crystal}

\begin{figure*}[t]
\centering
\includegraphics[width=\textwidth]{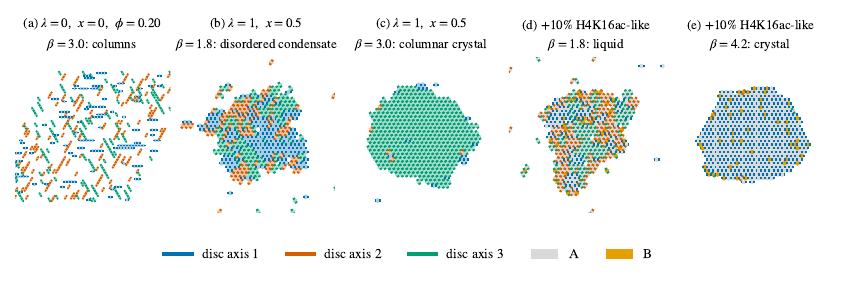}
\caption{\label{fig:snapshots}Representative configurations (illustration; separate short cooling runs, not used for any number). Hexagons are coloured by disc axis; thick edges mark disc faces. (a)~Columns without condensation, $\lambda=x=0$, $\phi=0.20$, $\beta=3.0$ (part of the box). (b)~Disordered condensate and (c)~columnar crystal of species A, $(\lambda,x)=(1,0.5)$, $\phi=0.089$. (d,e)~The same with 10\% H4K16ac-like particles (orange) in the liquid ($\beta=1.8$) and in the crystal ($\beta=4.2$), where they sit predominantly at the surface. (b)--(e) are cropped around the largest cluster.}
\end{figure*}

Figure~\ref{fig:snapshots} shows the three kinds of state, and Fig.~\ref{fig:states} the sequence of states along every cooling ramp.

\paragraph{Stacking alone gives columns.}
For $\lambda\le0$ (no rim attraction) particles assemble into columns but never condense [Fig.~\ref{fig:states}, top three rows]. Half the particles are in columns at $\beta=2.87$--$2.95$ ($\phi=0.089$) and $1.95$--$2.05$ ($\phi=0.20$), 1--4\% and 5--10\% below the ideal estimate of Eq.~\eqref{eq:1d}. At that point the columns are short, with weight-average length $L_w=1.8$--$2.7$, i.e.\ mostly dimers and trimers; at the end of the ramps they reach $L_w=45$--$60$. At $\phi=0.20$ and $\lambda<0$ the columns align along one lattice axis (axis order 1.00) without any rim contact, whereas at $\phi=0.089$ they do not (0.57--0.78). This resembles the isotropic and nematic phases of NCP columns at moderate osmotic pressure~\cite{Mangenot2003}, but alignment is easy on a lattice with three possible axes, and we do not draw a quantitative conclusion from it.

\begin{figure*}[t]
\centering
\includegraphics[width=\textwidth]{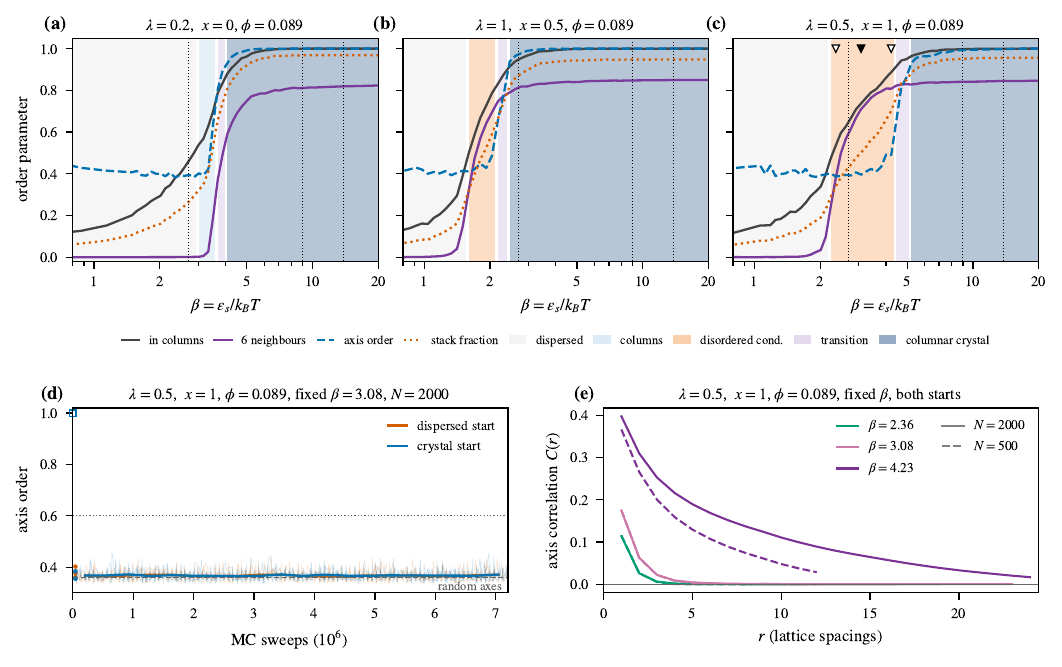}
\caption{\label{fig:orderparams}(a--c)~Order parameters along cooling ramps at $\phi=0.089$ (repeat means), for (a)~$\lambda=0.2$, $x=0$, (b)~$\lambda=1$, $x=0.5$ and (c)~$\lambda=0.5$, $x=1$. Background: state label. The axis order of a random arrangement is about 0.4. Dotted vertical lines: measured stacking energies 2.7~\cite{Funke2016}, 9~\cite{LinZhang2024} (model) and 13.8~$\kT$~\cite{Kruithof2009}, placed on the axis $\beta=\es/\kT$ as an order-of-magnitude guide only (Sec.~\ref{sec:stackingenergies}). Triangles in (c): the three $\beta$ of the fixed-$\beta$ runs (filled: $\beta=3.08$). (d)~Fixed $\beta=3.08$, $(\lambda,x)=(0.5,1)$, $N=2000$: global axis order against Monte Carlo sweeps (sampling time) from a dispersed and a single-domain crystal start, three repeats each. Thin lines: every stored configuration; thick lines: means over blocks of 25 configurations and over repeats; dots: first stored configuration; open square: crystal start (axis order 1); dashed: value for random axes; dotted: threshold 0.6 of the label ``disordered condensate''. (e)~Axis correlation $C(r)$ in the largest cluster at the three fixed $\beta$, both starts, second half of the runs, at $N=2000$ (solid) and $N=500$ (dashed); at $\beta=2.36$ and $3.08$ the two sizes coincide. Panels (d) and (e) are Fig.~\ref{fig:eqtest}(b) and (d) (Appendix~\ref{app:eqtest}).}
\end{figure*}

\begin{figure*}[t]
\centering
\includegraphics[width=\textwidth]{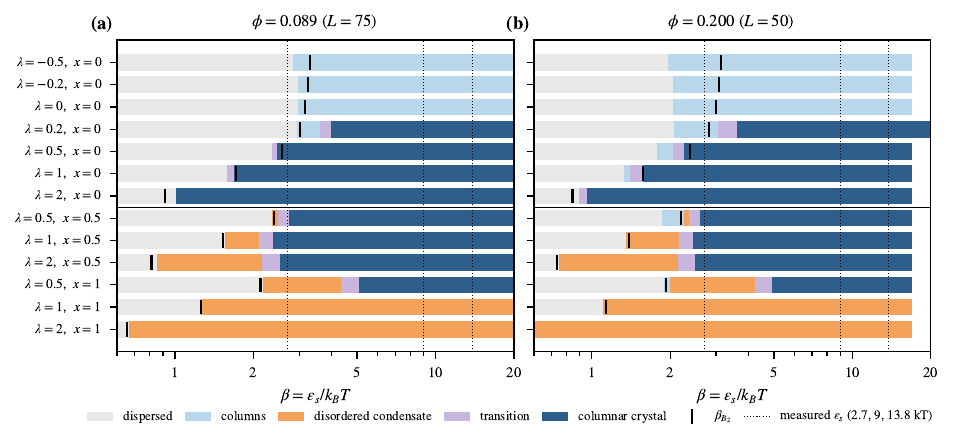}
\caption{\label{fig:states}State sequence along every cooling ramp (repeat means; labels as defined in Sec.~\ref{sec:model}) at (a)~$\phi=0.089$ and (b)~$\phi=0.20$. Rows above the horizontal line: $x=0$; below: $x>0$. Ticks: zero-parameter condensation estimate $\bBtwo$. Dotted lines: measured stacking energies as in Fig.~\ref{fig:orderparams}.}
\end{figure*}

\paragraph{Rim attraction condenses the columns.}
For $\lambda>0$ and $x=0$ every ramp ends in a single columnar crystal (one cluster and one axis domain in all 24 ramps). At $\lambda=0.2$ the transition has two steps: columns form near $\beta_{\rm 1D}$ while the system is still a gas (stack fraction rises, no particle has six neighbours), and condense later [Fig.~\ref{fig:orderparams}(a)]. At $\lambda\ge1$ columns, condensation and axis order appear together. Ordering (axis order $\ge0.9$) follows condensation by 0.05--0.42 in $\beta$. No disordered condensate appears at $x=0$ (a single repeat at one point excepted): when discs attract only discs and rims only rims, every contact in a condensate rewards alignment.

\paragraph{A non-specific contact separates condensation from ordering.}
With a disc--rim contact ($x>0$), the four maps whose ground state is the columnar crystal, $(\lambda,x)=(0.5,0.5)$, $(0.5,1)$, $(1,0.5)$ and $(2,0.5)$, first condense into a disordered condensate and order only on further cooling [Figs.~\ref{fig:orderparams}(b,c) and \ref{fig:states}]. This holds for the repeat-mean sequences at both densities and in 21 of their 24 ramps; in the other three, all for $(0.5,0.5)$ (two at $\phi=0.089$, one at $\phi=0.20$), no grid point is labelled disordered condensate (this map has the narrowest window, see below). The other two maps with $x>0$, $(1,1)$ and $(2,1)$, condense and stay disordered, without columns (see the controls below). The liquid window is narrowest for $(\lambda,x)=(0.5,0.5)$ (one or two $\beta$ points near 2.3--2.4) and widest for $(0.5,1)$ (from $\beta\approx2.0$ to $4.3$); axis order reaches 0.9 at $\beta=2.4$--$5.1$.

Figs.~\ref{fig:orderparams}(c)--(e) show that condensation precedes long-range orientational ordering for $(\lambda,x)=(0.5,1)$ at $\phi=0.089$. The cooling scan [Fig.~\ref{fig:orderparams}(c)] shows a dense cluster forming before strong global alignment. At fixed $\beta=3.08$, dispersed and crystalline starts converge to the same dense state [Fig.~\ref{fig:orderparams}(d)], with 93\% of particles in the largest cluster, and axis correlations decay within about one lattice spacing at both system sizes [Fig.~\ref{fig:orderparams}(e)]: up to at least $\beta=3.08$ the intermediate state is an equilibrium, orientationally disordered condensate. The same holds at $\beta=2.36$ ($\xi=0.68$; axis order 0.363 against 0.360 for random axes; Table~\ref{tab:eqtest}). From $\beta\approx3.1$--$3.2$ (cooling ramps, $N=500$) up to $\beta_{\rm axis}$ the condensate crosses over to growing alignment in mobile domains. On the cooling ramps ($N=500$) the axis order exceeds the random value by 0.00--0.02 up to $\beta=3.08$, by 0.02--0.04 at $\beta=3.24$--$3.80$ and by about 0.1 at $4.01$ and $4.23$. At $\beta=4.23$ the fixed-$\beta$ runs give an axis order of 0.51 (random: 0.37); the aligned domains form and re-form during sampling, with each of the three axes in turn the majority, and the axis correlations grow with $N$ ($\xi=7.5$ lattice spacings and $\xi/R=0.32$ at $N=2000$, with $R$ the radius of the cluster; Table~\ref{tab:eqtest}). The label ``disordered condensate'' of Fig.~\ref{fig:states}, axis order $<0.6$, covers both parts of this window.

Two maps serve as controls. The isotropic map $(1,1)$ condenses and never orders: the stack fraction stays at 0.32, the value for random orientations, and the condensate has 11--14 orientational domains. The map $(2,1)$ condenses with no stacking at all (stack fraction $<0.003$) and reaches the energy of its stacking-free ground state up to the surface factor ($0.948\,e_{\rm tile}$), without ordering into the two-orientation cell of that ground state; it is the corner where non-specific attraction suppresses stacking.

\subsection{What predicts what}
\label{sec:whatpredicts}

\begin{figure}[t]
\centering
\includegraphics[width=\columnwidth]{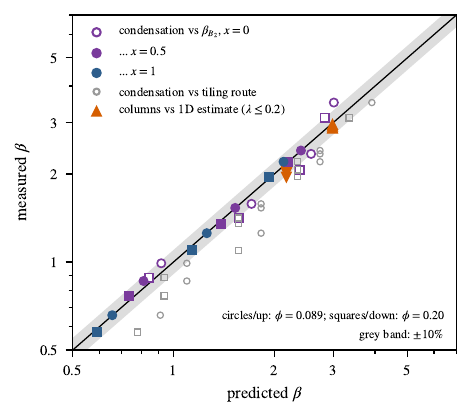}
\caption{\label{fig:predictors}Measured against predicted $\beta$ for all condensing maps (both densities): condensation against $\bBtwo$ (filled for $x>0$) and against the tiling route (grey), and column formation against the ideal estimate $\beta_{\rm 1D}$, Eq.~\eqref{eq:1d}, for $\lambda\le0.2$, $x=0$. Grey band: $\pm10\%$.}
\end{figure}

Table~\ref{tab:cond} and Fig.~\ref{fig:predictors} compare the measured condensation point with the two estimates. The second-virial estimate $\bBtwo$ is within 0--17\% in all 20 condensing cases; with a disc--rim contact ($x>0$) it is within 0--6\%. The tiling estimate predicts condensation 6--21\% too late for $x\le0.5$ and up to 31\% too late for $x=1$: it describes the energy of the crystal, whereas these systems condense first into a liquid whose free energy contains the orientational entropy that $b_2$ averages over. At $x=0$ the tiling route is also late (by 6--14\%), consistent with condensation being helped by columns already formed in the gas.

Columns follow the ideal estimate of Eq.~\eqref{eq:1d} for $\lambda\le0.2$ (Fig.~\ref{fig:predictors}); for $\lambda\ge0.5$ columns form only on condensation, before $\beta_{\rm 1D}$ is reached.

Ordering is not set by a mean-field energy balance. Equating the energy of the crystal with the mean-field free energy of the disordered condensate, $3u(\beta)=\beta|e_{\rm tile}|$, places ordering within 10\% of $\beta_{\rm axis}$ in only 4 of 12 cases (off by $-55$ to $-62\%$ in six and $+31\%$ in two; in four further cases the condition has no root). The balance treats the condensate as orientationally uncorrelated, whereas the liquid already contains local stacking correlations well beyond mean field (Sec.~\ref{sec:mixtures}). On cooling, ordering lags condensation, increasingly so with $x$. For the host map $(1,0.5)$, heating ramps from the crystal melt it at $\beta=2.40$ and $2.39$, within 1.2\% of the ordering points on cooling and well inside one grid step (6.0--6.3\% there), so for this map the lag (a factor 1.6--1.8) is not supercooling of the disordered condensate; for the other maps ordering was located on cooling only. For $(0.5,1)$, where the lag is 2.3 at $\phi=0.089$, no heating ramps were run. Instead, the fixed-$\beta$ runs show that the dense state is not kinetically trapped: single-domain crystals started at $\beta=2.36$, $3.08$ and $4.23$ reach the range of axis order of the converged state by the first stored configuration, after $4.3\times10^4$ of $7.2\times10^6$ Monte Carlo sweeps, and converge to the same state as dispersed starts [Fig.~\ref{fig:orderparams}(d), Appendix~\ref{app:eqtest}]. The sweeps count sampling with teleports and cluster moves and carry no kinetic meaning. At $\beta=3.08$ and $4.23$, where both starts are condensed (largest-cluster fraction 0.93 and 0.99), the perfect-crystal start has the lower energy (energy per particle $e=-1.81$ and $-1.93$, against $-1.61$ and $-1.82$ in the converged state, in units of $\es$), so the condensate is not selected by energy alone. The ordering point $\beta_{\rm axis}$, and with it the lag, is an operational onset: it depends on the thresholds and, near $\beta_{\rm axis}$, on system size. Over all 38 stored conditions (single-species scans, mixtures, size check and heating ramps), varying the six-neighbour threshold over 0.10--0.30 and the axis threshold over 0.80--0.95 shifts $\beta_{\rm axis}$ by a median 4.8\% and at most 13.4\% (at most 1.84 grid steps), and $\beta_{\rm cond}$ by a median 2.7\% and at most 9.0\%; the lag of $(0.5,1)$ at $\phi=0.089$ stays at or above 2.05 for every pair of thresholds. We have no quantitative rule for the lag.

\begin{table}[t]
\caption{\label{tab:cond}Condensation point $\beta_{\rm cond}$ (crossing of the repeat-mean curve, Sec.~\ref{sec:model}) against the second-virial estimate $\bBtwo$ and the tiling estimate $\beta_{\rm tile}$; errors $100(\beta_{\rm cond}/\beta-1)$ in percent for each estimate $\beta$. Last column: ordering point on cooling; $^c$on heating from the crystal (same grid in reverse), $\beta_{\rm axis}=2.40$ ($\phi=0.089$) and $2.39$ ($\phi=0.20$), $\beta_{\rm cond}=1.53$ and $1.35$. Per-repeat crossings span at most 3\% (median 1\%) in $\beta_{\rm cond}$ and at most 7\% (median 2.6\%) in $\beta_{\rm axis}$; the $\beta$ grid has geometric steps of 4.8--8.7\% and crossings are interpolated, so errors of a few percent are at the resolution of the scan. $^a$Isotropic lattice gas. $^b$Stacking-free ground state.}
\centering
\footnotesize
\setlength{\tabcolsep}{3.2pt}
\begin{tabular}{llccccccc}
\toprule
$\lambda$ & $x$ & $\phi$ & $\beta_{\rm cond}$ & $\bBtwo$ & \% & $\beta_{\rm tile}$ & \% & $\beta_{\rm axis}$ \\
\midrule
0.2 & 0 & 0.089 & 3.51 & 3.01 & +17 & 3.91 & -10 & 3.91 \\
0.2 & 0 & 0.20 & 3.11 & 2.83 & +10 & 3.35 & -7 & 3.54 \\
0.5 & 0 & 0.089 & 2.34 & 2.58 & -9 & 2.74 & -14 & 2.49 \\
0.5 & 0 & 0.20 & 2.07 & 2.38 & -13 & 2.34 & -12 & 2.29 \\
1 & 0 & 0.089 & 1.58 & 1.71 & -8 & 1.83 & -13 & 1.66 \\
1 & 0 & 0.20 & 1.41 & 1.57 & -10 & 1.56 & -10 & 1.53 \\
2 & 0 & 0.089 & 0.99 & 0.92 & +8 & 1.10 & -10 & 1.04 \\
2 & 0 & 0.20 & 0.88 & 0.84 & +5 & 0.94 & -6 & 0.98 \\
\addlinespace
0.5 & 0.5 & 0.089 & 2.41 & 2.40 & 0 & 2.74 & -12 & 2.68 \\
0.5 & 0.5 & 0.20 & 2.20 & 2.20 & 0 & 2.34 & -6 & 2.60 \\
1 & 0.5 & 0.089 & 1.53 & 1.53 & 0 & 1.83 & -16 & 2.42$^c$ \\
1 & 0.5 & 0.20 & 1.35 & 1.38 & -2 & 1.56 & -13 & 2.42$^c$ \\
2 & 0.5 & 0.089 & 0.86 & 0.81 & +6 & 1.10 & -21 & 2.53 \\
2 & 0.5 & 0.20 & 0.77 & 0.74 & +4 & 0.94 & -18 & 2.53 \\
\addlinespace
0.5 & 1 & 0.089 & 2.20 & 2.13 & +3 & 2.74 & -20 & 5.11 \\
0.5 & 1 & 0.20 & 1.96 & 1.93 & +1 & 2.34 & -16 & 5.01 \\
1 & 1$^a$ & 0.089 & 1.25 & 1.26 & 0 & 1.83 & -31 & -- \\
1 & 1$^a$ & 0.20 & 1.10 & 1.13 & -3 & 1.56 & -30 & -- \\
2 & 1$^b$ & 0.089 & 0.66 & 0.66 & 0 & 0.91 & -28 & -- \\
2 & 1$^b$ & 0.20 & 0.58 & 0.59 & -3 & 0.78 & -26 & -- \\
\bottomrule
\end{tabular}
\end{table}

\subsection{Where the measured stacking energies fall}
\label{sec:stackingenergies}
Because $\beta=\es/\kT$, Figs.~\ref{fig:orderparams} and \ref{fig:states} can be placed against the measured stacking energies. The placement is an order-of-magnitude, model-internal one: a lattice particle has two stacking and four rim neighbours and six discrete orientations, a particle in a three-dimensional columnar phase two stacking and six lateral neighbours and continuous orientations; coordination and orientational entropy enter $\beta_{\rm 1D}$ and $\bBtwo$ directly [Eqs.~\eqref{eq:b2} and \eqref{eq:1d}]; and the measured values come from arrays and origami pairs, not from free NCPs. At $2.7\,\kT$, the DNA-origami value~\cite{Funke2016}, a system with stacking alone is just below the column threshold of Eq.~\eqref{eq:1d} at $\phi=0.089$ and just above it at $\phi=0.20$; columns at that point are mostly dimers. With rim attraction, the maps with $x=0.5$ are at or just past their ordering point at $2.7\,\kT$ ($\beta_{\rm axis}=2.4$--$2.7$), and the map $(\lambda,x)=(0.5,1)$ is inside its liquid window. At $9$ and $13.8\,\kT$~\cite{LinZhang2024,Kruithof2009} every map with a columnar ground state is deep in the ordered columnar state at both densities. Within this model, therefore, a liquid-like condensate of free NCPs is found on cooling only when the effective stacking energy is within a few $\kT$ of the condensation point, and stacking energies at the upper end of the measured range correspond to the ordered columnar state at these densities. Lattice densities are not calibrated against molar concentrations; these are relative statements, not a calibration of the model against experiment.

\subsection{Mixtures: marks shift ordering, not condensation}
\label{sec:mixtures}

\begin{figure*}[t]
\centering
\includegraphics[width=\textwidth]{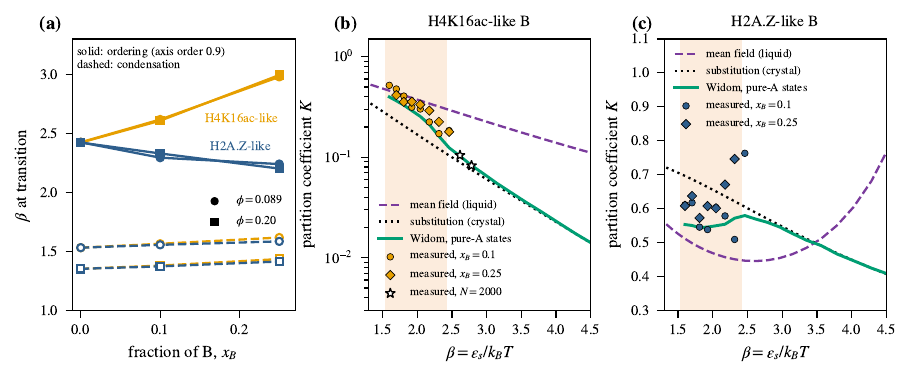}
\caption{\label{fig:mixtures}Mixtures with A $=(\lambda,x)=(1,0.5)$; H4K16ac-like B $(f,r)=(0.25,0.9)$, H2A.Z-like B $(1.5,0.65)$. (a)~Condensation (dashed, open) and ordering (solid, filled) points against the fraction of B. (b,c)~Partition coefficient $K$ of B between bulk condensate and gas at $\phi=0.089$: measured in the mixtures (symbols; only points with at least 10 A gas particles per snapshot; stars: size check at $N=2000$), and zero-parameter estimates for dilute B: mean field for the liquid, substitution into the ideal crystal, and the Widom identity change on pure-A configurations (green; drawn over condensed points of pure A). Shaded: liquid window of pure A.}
\end{figure*}

Every mixture shows the same sequence as pure A: dispersed, disordered condensate, one columnar crystal [Fig.~\ref{fig:mixtures}(a)] (with one point labelled columns at the onset for H2A.Z-like B at $x_B=0.25$, $\phi=0.20$). The H4K16ac-like minority barely moves condensation ($\beta_{\rm cond}=1.53\to1.56$ and $1.62$ at $x_B=0.1$ and $0.25$, $\phi=0.089$; $1.35\to1.38$ and $1.43$ at $\phi=0.20$) but delays ordering, from $\beta_{\rm axis}=2.42$ to $2.62$ and $2.98$ ($2.61$ and $2.99$ at $\phi=0.20$): the liquid window widens by about half in $\beta$ at $x_B=0.25$. The delay is not supercooling: heating the $x_B=0.25$ crystal ($\phi=0.089$) melts it at $\beta=2.98$, against $2.40$ for pure A on heating, and its condensation point is unchanged ($1.62$ on both branches). The H2A.Z-like minority shifts condensation about as little ($\beta_{\rm cond}=1.55$ and $1.58$ at $x_B=0.1$ and $0.25$; $1.37$ and $1.41$ at $\phi=0.20$) and advances ordering slightly, to $\beta_{\rm axis}=2.29$ and $2.24$ ($2.33$ and $2.20$ at $\phi=0.20$). For both minorities, $\beta_{\rm cond}$ is within 3\% of the second-virial estimate of Eq.~\eqref{eq:b2} with the Boltzmann factors of the four species pairs weighted by composition. A mark that weakens stacking thus acts on order and not on condensation, the pattern suggested by array experiments~\cite{ShogrenKnaak2006,Allahverdi2011}, here obtained in a system without connectivity.

\paragraph{Partitioning.}
The measured partition coefficients follow the zero-parameter estimates of Sec.~\ref{sec:predictors} (Table~\ref{tab:K}), except that mean field underestimates the liquid values of H2A.Z-like B by 20--31\% (see below). H4K16ac-like B is depleted 2--3-fold from the liquid (per-point medians $K=0.31$ and $0.38$, pooled $0.53$; mean field $0.30$--$0.52$, falling over the window, Table~\ref{tab:K}) and about 20-fold from the crystal ($K=0.038$--$0.048$ pooled over the first points after ordering, where some gas remains; substitution $0.04$--$0.08$). H2A.Z-like B, whose rim scale is fitted to the condensability of H2A.Z (Sec.~\ref{sec:model}), is depleted 1.4--1.6-fold from the liquid ($K=0.62$ and $0.72$; mean field $0.47$--$0.54$) and 1.7--1.9-fold from the crystal ($0.54$ and $0.58$, pooled over the first points after ordering; substitution $0.55$--$0.62$): its gain in stacking does not compensate the loss of rim attraction in either phase. The H4K16ac-like minority is therefore depleted already from the liquid, not only on ordering.

\begin{table}[t]
\caption{\label{tab:K}Partition coefficient of B (dilute rule, pooled over the window) and zero-parameter predictions, $x_B=0.1$; H4K16ac-like B $(f,r)=(0.25,0.9)$, H2A.Z-like B $(1.5,0.65)$. Liquid: disordered-condensate window; crystal: columnar-crystal window. $^a$Per-point median. $^b$Largely set by the first two points after ordering. $^c$Falls from the first to the last point of the window on cooling.}
\centering
\footnotesize
\setlength{\tabcolsep}{3pt}
\begin{tabular}{llccccc}
\toprule
B & $\phi$ & \multicolumn{2}{c}{liquid} & \multicolumn{3}{c}{crystal} \\
\cmidrule(lr){3-4}\cmidrule(lr){5-7}
 & & $K$ & MF & $K$ & subst. & Widom \\
\midrule
H4K16ac & 0.089 & 0.41 (0.31$^a$) & 0.30--0.48$^c$ & 0.048$^b$ & 0.04--0.08 & $\approx K_{\rm cr}$ \\
H4K16ac & 0.20 & 0.53 (0.38$^a$) & 0.30--0.52$^c$ & 0.043$^b$ & 0.04--0.08 & $\approx K_{\rm cr}$ \\
H2A.Z & 0.089 & 0.62 (0.60$^a$) & 0.47--0.51$^c$ & 0.54$^b$ & 0.55--0.62 & $\approx K_{\rm cr}$ \\
H2A.Z & 0.20 & 0.72 (0.71$^a$) & 0.47--0.54$^c$ & 0.58$^b$ & 0.55--0.62 & $\approx K_{\rm cr}$ \\
\bottomrule
\end{tabular}
\end{table}

\paragraph{Widom estimator and liquid correlations.}
Because the gas nearly disappears once the crystal forms, measured crystal values rest on few points. The Widom identity change on pure-A configurations does not need a gas. Deep in the crystal it reproduces dilute substitution exactly (median $\ln(K/K_{\rm cr})=0.004$ and $0.008$ for H4K16ac-like, $-0.0003$ to $-0.0001$ for H2A.Z-like B); near melting, thermal disorder raises $K$ by up to $\times1.19$ for H4K16ac-like and lowers it to $\times0.96$ for H2A.Z-like B [Fig.~\ref{fig:mixtures}(b,c)]. The two crystal points of the $N=2000$ size check agree with it within 2\%. In the liquid, mean field overestimates the incorporation of H4K16ac-like B by about 20\% relative to the Widom estimate (median $\ln(K_{\rm Widom}/K_{\rm MF})=-0.23$ and $-0.19$) and underestimates that of H2A.Z-like B by about 11\% ($+0.11$, $+0.10$); for H4K16ac-like B the ratio $K_{\rm Widom}/K_{\rm MF}$ falls from 0.87 to 0.70 across the window. The pure-A liquid is more stacked than mean field assumes: a bulk particle has 1.15--1.43 stacking contacts at $\phi=0.089$ and 1.08--1.50 at $\phi=0.20$, rising on cooling across the window, against $2/3$ for random orientations (a particle shows a disc face to a given neighbour with probability $1/3$, so a bond is a stacking contact with probability $1/9$) and 0.86--0.94 for independent bonds with Boltzmann-weighted face pairs, the assumption behind Eq.~\eqref{eq:Kmf}: 24--60\% more than mean field. In the mixtures at $x_B=0.1$, a bulk H4K16ac-like B has 0.73--1.13 stacking contacts and a bulk H2A.Z-like B 1.25--1.72, against 1.08--1.56 for their A neighbours. A B particle placed in the liquid therefore meets more disc faces arranged for stacking than the six independent neighbours of Eq.~\eqref{eq:Kmf}; weakened stacking costs it more and enhanced stacking gains it more than mean field predicts, which is the sign of both deviations, and the Widom estimator, computed on these environments, reproduces them. Measured liquid values lie above Widom, by 10\% and 21\% for H2A.Z-like and by 15--34\% for H4K16ac-like B; using the actual (non-ideal) gas as reference brings H2A.Z-like B within 3\% and removes about half of the difference for H4K16ac-like B at $\phi=0.089$ and most of it at $\phi=0.20$.

\subsection{Marked particles adsorb at the surface of the ordered domain}
\label{sec:surface}

\begin{figure*}[t]
\centering
\includegraphics[width=\textwidth]{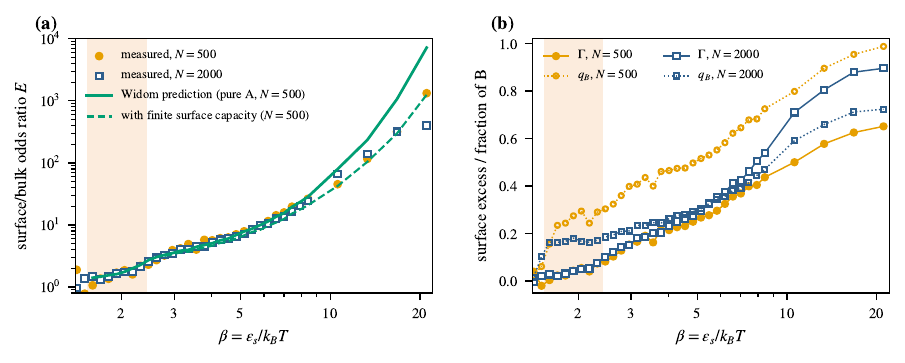}
\caption{\label{fig:surface}H4K16ac-like B, $x_B=0.1$, $\phi=0.089$, $N=500$ and $N=2000$ ($L=75$ and $150$). (a)~Surface-to-bulk odds ratio $E$ of B in the condensate, Eq.~\eqref{eq:KE}: measured, and the zero-parameter Widom prediction $E_{\rm pred}$, Eq.~\eqref{eq:Epred}, from pure-A configurations at $N=500$ (solid line); dashed: the same with finite surface capacity, Eq.~\eqref{eq:EFD}, at the measured $N=500$ bulk composition. (b)~Per-site surface excess $\Gamma$ and fraction of all B on the condensate surface, $q_B$, Eq.~\eqref{eq:Gamma}. Shaded: liquid window of pure A. For $\beta\ge10.6$ the disc-exposed surface sites are saturated with B (Appendix~\ref{app:saturation}).}
\end{figure*}

Where does the H4K16ac-like B go when the crystal forms? Not to the gas: in the crystal window less than 1\% of B is in the gas. Instead, 54--59\% of B ($x_B=0.1$) sits on the crystal surface, against 11--12\% of A (Fig.~\ref{fig:snapshots}(e)). In the liquid the surface excess is small ($\Gamma=0$--$0.06$), and depleted B is found in the gas; the adsorption appears only after ordering and grows on cooling, from $\Gamma\approx0.13$ at $\beta=2.8$ to $0.30$ ($N=500$) and $0.36$ ($N=2000$) at $\beta=5.8$ [Fig.~\ref{fig:surface}(b)].

A size check ($N=500$ against $2000$ at the same density, three repeats each) shows that this is nearly a per-site property (Fig.~\ref{fig:surface}). The surface-to-bulk odds ratio $E$, Eq.~\eqref{eq:KE}, which divides out the bulk composition, changes by 7\% with size (ratio $N=2000$/$500$: $0.93$, 95\% interval $0.88$--$0.99$, crystal window; $1.03$ in the liquid). Neither $\Gamma$ nor $q_B$ scales as simply: $\Gamma$ is 15\% higher at $N=2000$ (ratio $1.15$, $1.12$--$1.19$), and $q_B$ falls by a factor $0.61$ rather than the $0.5$ expected for a surface growing as $N^{1/2}$. Both follow from the fixed total amount of B: the larger crystal's bulk retains more of it (bulk B fraction 0.071--0.081 against 0.053--0.072).

The Widom estimator predicts the odds ratio without fitting. From pure-A configurations at $N=500$, $E_{\rm pred}$, Eq.~\eqref{eq:Epred}, matches the measured $E$ at both sizes within about $\pm20\%$ for $\beta=2.8$--$8.4$ (19 points; e.g.\ $8.7$ against $8.45$ and $8.44$ at $\beta=5.48$), and together with the measured bulk composition it reproduces $\Gamma$ ($0.284$ against $0.277$ at $N=500$, $0.325$ against $0.311$ at $N=2000$, crystal-window medians). Toward the cold end of this range the surface is no longer dilute ($y_{\rm surf}=0.37$--$0.60$ for $\beta=6.2$--$8.4$), and the finite-capacity correction, Eq.~\eqref{eq:EFD}, lowers the prediction from pure-A surfaces by 15--27\% at the $N=500$ bulk composition (20--38\% at $N=2000$). The agreement there therefore relies partly on the surfaces of the mixtures differing from those of pure A: the same occupation computed on the mixtures' own configurations (below) is within 17\% of the measured $E$ at every point of this range.

For $\beta\ge10.6$ (four points, $\es\gtrsim10\,\kT$) the dilute prediction exceeds the measured $E$ by factors of 1.8--5.4 at $N=500$ and 1.2--18 at $N=2000$. The cause is saturation of the disc-exposed surface sites, with the species labels in equilibrium on a geometry frozen on cooling, not B trapped in the bulk; with finite surface capacity, Eq.~\eqref{eq:EFD}, the prediction is within 11\% of the measured $E$ at $N=500$ (Appendix~\ref{app:saturation}).

Which surface sites a mark selects follows from the contact it weakens (post hoc, Appendix~\ref{app:siteclass}). On the stored pure-A configurations of $(\lambda,x)=(0.5,1)$ and $(1,0.5)$, which have the same stacking and disc--rim energies and differ only in the rim--rim energy, we divide the condensate surface into disc-exposed sites, where a disc face of the resident particle faces an empty site, and rim-only sites, and compare the Widom weight, Eq.~\eqref{eq:widom}, with that of the interior, in the dilute limit (finite surface capacity not included; Table~\ref{tab:siteclass}). A guest with only stacking weakened, $(f,r)=(0.25,1)$, selects disc-exposed sites on both maps tested, in both windows and at both densities: at $\phi=0.089$, $\ln(\langle w\rangle_{\rm disc}/\langle w\rangle_{\rm int})=0.39$ on both maps in the liquid and $2.97$ and $1.55$ in the crystal, against $0.01$--$0.13$ and $0.28$--$0.75$ at rim-only sites. A guest with only the non-specific contacts weakened, $(1,0.9)$, is enriched at the surface ($0.09$--$0.35$) without selecting disc-exposed sites (difference $-0.07$ to $+0.05$). A guest with stacking enhanced instead, $(f,r)=(1.5,1)$, shows the opposite: it avoids disc-exposed sites (selectivity $-0.44$ and $-0.26$ in the liquid, $-1.97$ and $-0.94$ in the crystal at $\phi=0.089$, negative in every repeat), while rim-only sites stay within $0.1$ of the interior. Selective adsorption at disc-exposed sites requires weakened stacking and appears on both maps tested, whose rim--rim energies differ; its size differs between them (crystal selectivity $2.22$ and $1.28$, at different $\beta$).

\section{Comparison with condensability measurements}
\label{sec:experiment}

\begin{figure*}[t]
\centering
\includegraphics[width=\textwidth]{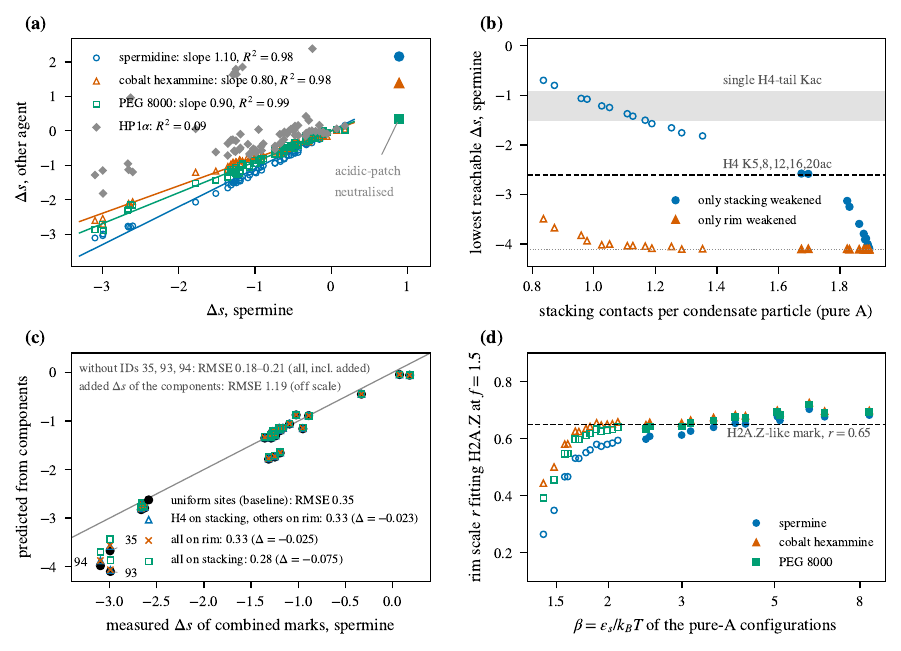}
\caption{\label{fig:condenseq}Comparison with the condensability of 112 defined nucleosomes, spiked as a pooled library at 1\% (v/v) into unmodified nucleosomes~\cite{Park2025}; $\Delta s$ is the score relative to the mean of the five unmodified copies in the library. (a)~$\Delta s$ with spermidine, cobalt hexammine, PEG~8000 and HP1$\alpha$ against $\Delta s$ with spermine, for the 66 members carrying tail acetylation or crotonylation, K-to-M or R-to-A mutations, H3 methylation or combinations of these; lines: fits through the origin ($R^2$ relative to the mean of the data). Large filled symbols: neutralised acidic patch (not in the fits). (b)~Most negative $\Delta s$ (spermine readout, Eq.~\eqref{eq:readout}) that a dilute guest can reach when only its stacking contacts or only its rim and disc--rim contacts are weakened, computed on pure-A configurations, against the stacking contacts per condensate particle of the pure-A host. Open symbols: liquid window; filled: columnar window; both densities. Band: measured single H4-tail acetylations (K5, K8, K12, K16, K20); dashed: acetylation of all five; dotted: floor of the assay, $-s_{\rm WT}$. (c)~The 27 members with combined marks, spermine: $\Delta s$ predicted from the components, each calibrated on its own measured $\Delta s$, against the measured value; median prediction over the 12 points of the columnar window. Filled: uniform sites (the $\ln K$ of the components add before the readout), the baseline; open: three assignments of the marks to contacts, with the same readout. Legend: RMSE and paired difference $\Delta$ from uniform sites. Labelled: IDs 35, 93 and 94. Added $\Delta s$ (RMSE 1.19) is off scale. (d)~Rim scale $r$ that reproduces the measured $\Delta s$ of H2A.Z at the stacking scale $f=1.5$ of the H2A.Z-like mark, for three agents; open: liquid window, filled: columnar window, both densities. Dashed: $r=0.65$, the centre of the columnar-window range, used for the H2A.Z-like mark in Sec.~\ref{sec:mixtures}.}
\end{figure*}

\paragraph{Data.}
Park \emph{et al.}~\cite{Park2025} measured the condensability of a library of 112 DNA-barcoded nucleosomes on Widom 601 DNA, each carrying a defined histone modification, variant or mutation, or a combination of them. The library was spiked at 1\% (v/v) into reconstituted human nucleosomes and condensed with spermine, spermidine, cobalt hexammine, PEG~8000 or HP1$\alpha$; the score of a member is $s=-\ln$ of its fraction left in the supernatant after sedimentation, determined by sequencing and, for this library, averaged over many titration points of the condensing agent~\cite{Park2025}, in three replicates. We use the deposited scores (GEO GSE252941) and the composition of each member from the Source Data of Ref.~\cite{Park2025}. The 112 members are the barcodes in the deposited score files: the authors removed three (IDs 71, 78 and 113, which carry a restriction site in the barcode), and the free-DNA controls are not scored. We report $\Delta s=s-s_{\rm WT}$, with $s_{\rm WT}$ the mean of the five unmodified copies in the library ($4.11$ for spermine). The five copies differ by a standard deviation of 0.03--0.08 between agents, which sets the noise floor. With the pool at 1\% (v/v) in an unmodified background, each member is a dilute B in an A host, and apart from the HP1$\alpha$ series, which was condensed in a buffer containing 5\% PEG~8000, no protein is involved.

\paragraph{Mapping.}
For a dilute guest X, the ratio of its partition coefficient between the whole condensate (bulk and surface) and solution to that of A, which we call the condensate partition coefficient to distinguish it from the bulk coefficient $K$ of Eq.~\eqref{eq:KE}, is
\begin{equation}
K_X=K_{\rm cond}/K_{\rm gas},
\label{eq:Kx}
\end{equation}
with $K_c$ the Widom ratio of Eq.~\eqref{eq:widom} pooled over the condensate sites (clusters of at least 50 particles, bulk and surface) or the gas sites of the stored pure-A configurations. By Eq.~\eqref{eq:linear}, the bond energy of the guest at orientation $\psi$ is
\begin{equation}
e_X(\psi)=\tfrac12 e_A(\psi)+\tfrac12\left[f\,e^{\rm st}(\psi)+r\,e^{\rm rim}(\psi)\right],
\label{eq:eX}
\end{equation}
where $e^{\rm st}$ and $e^{\rm rim}$ are the stacking part and the rim plus disc--rim part of $e_A(\psi)$. $K_X$ for any $(f,r)$ therefore follows from one pass over the stored configurations; it reproduces the Widom values of Sec.~\ref{sec:mixtures} to $2\times10^{-15}$, and $f$ or $r$ below zero (a repulsive contact) is allowed. At a titration point where a fraction $e^{-s_{\rm WT}}$ of A remains in solution, the amount of A in the condensate is $e^{s_{\rm WT}}-1$ times that in solution, so that
\begin{equation}
s_X=\ln\left[1+\left(e^{s_{\rm WT}}-1\right)K_X\right],\qquad \Delta s=s_X-s_{\rm WT},
\label{eq:readout}
\end{equation}
which equals $\ln K_X$ for weak marks and saturates at $-s_{\rm WT}$ for a member that does not condense. Equation~\eqref{eq:readout} describes one titration point, at which the mean $s_{\rm WT}$ applies. The measured score averages $-\ln$ of the fraction in solution over titration points, which is not $-\ln$ of the fraction at a mean point, so Eq.~\eqref{eq:readout}, and in particular its saturation, is an approximation of unknown size. Applying Eq.~\eqref{eq:readout} at each titration point would remove it, but per-titration survival fractions or counts for the library are not deposited (GEO GSE252941 holds the titration-averaged scores, and the per-titration files read by the authors' analysis code are not in its repository), so the two bounds stay. The opposite bound is $\Delta s=\ln K_X$, without saturation; we report both. The $\beta$ of the experiment is not known. We evaluate Eqs.~\eqref{eq:Kx}--\eqref{eq:readout} at every $\beta$ of the liquid window (13 points, both densities) and at six points spread over the columnar window at each density ($\beta=2.5$--$8.4$).

\paragraph{One energy scale per agent.}
Spermidine, cobalt hexammine and PEG shift the 66 members with tail acetylation or crotonylation, K-to-M or R-to-A mutations, H3 methylation and their combinations in proportion to spermine [Fig.~\ref{fig:condenseq}(a)]: slopes 1.10, 0.80 and 0.90, $R^2=0.98$--$0.99$. This is consistent with a mark changing the same contacts in the same proportion with three multivalent cations and a crowder, and with each agent setting an overall energy scale, as $\beta$ does in the model. In the model the correspondence is approximate: the ratio of the effect of a stacking-only mark ($f=0$) to that of a rim-only mark ($r=0.6$) rises from 0.58 to 0.75 across the liquid window and lies between 0.94 and 1.22 in the columnar window, so mark effects scale together only within one kind of condensate. HP1$\alpha$ does not follow ($R^2=0.09$; H3K9me3 $+2.38$), nor do the neutralised acidic patch (H2A E56A, E61A, E64A, D90A, E91A, E92A with H2B E105A, E113A: $+0.35$ with PEG to $+2.16$ with spermidine), the ubiquitylations (H2BK120ub $-1.50$ to $-2.65$) and H3Y41ph ($+0.56$ with spermine). Reader binding, the net charge of the particle and the bulk of ubiquitin are not in the model, and these members are not used below.

\paragraph{Which contacts H4-tail acetylation acts on.}
A condensate particle of pure A has 0.84--1.35 stacking, 2.5--3.2 rim--rim and 1.0--1.5 disc--rim contacts in the liquid window, so that stacking carries 21--27\% of its bond energy, and 1.67--1.90, 3.55--3.79 and at most 0.38 in the columnar window (31--33\%). A guest whose stacking contacts are made repulsive does not leave the condensate: it rotates and keeps its rim contacts. Weakening stacking alone therefore cannot lower $\Delta s$ below a floor set by the stacking contacts the host offers, $-0.70$ to $-1.82$ in the liquid and $-2.58$ to $-4.11$ in the columnar window with the spermine readout, whereas weakening the rim alone reaches the floor of the assay, $-s_{\rm WT}$, except near the onset of condensation [Fig.~\ref{fig:condenseq}(b)]. The single H4-tail acetylations measure $-0.91$ to $-1.51$ with spermine, and acetylation of all five lysines $-2.60$. If H4-tail acetylation weakened stacking alone, as assumed for the H4K16ac-like mark, the condensate would have to offer about 1.7 or more stacking contacts per particle, as the model's columnar state does; in the liquid window, H4-tail acetylation must weaken rim contacts as well. The threshold is a property of this model: it follows from the cross rule $J^{AB}_{\rm stack}=-(1+f)/2$, which leaves half of each stacking contact to a guest whose own tail contribution is removed, from the six lattice orientations, through which the guest escapes by rotating, and from the two stacking and four rim neighbours of a lattice site, and it was computed on the host map $(\lambda,x)=(1,0.5)$. On the stored configurations of the map $(0.5,1)$, whose rim--rim and disc--rim contacts are equally strong, the same floor reaches full H4 acetylation at 1.64 stacking contacts per particle and the single acetylations at 0.92--1.14 (1.70 and 0.91--1.17 on the host map), so between these two maps the threshold does not depend on the strength of the non-specific contacts. Read as stacking alone in the columnar window, the data give $f=0.42$--$0.88$ for single H4 acetylations ($0.11$--$0.80$ for K16ac) and between $0.62$ and $-0.41$ for acetylation of all five lysines. NCPs aggregated by spermidine form a dense isotropic phase, a disordered columnar phase or two- and three-dimensional hexagonal phases, the ordered ones close to the precipitation line~\cite{Bertin2007}, so columnar-like condensates are plausible under the conditions of the assay; the model alone does not decide which applies.

\paragraph{The two marks of this study.}
Without fitting, the H4K16ac-like mark, $(f,r)=(0.25,0.9)$, gives $\Delta s=-0.34$ to $-1.18$ in the liquid and $-1.57$ to $-4.37$ in the columnar window over the four agents; H4K16ac measures $-1.16$ (cobalt hexammine) to $-1.82$ (spermidine), between the two windows. A stacking-enhanced mark for H2A.Z, $(1.5,0.8)$, gives $-0.09$ to $0$ in the liquid and $+0.16$ to $+0.94$ in the columnar window, whereas H2A.Z measures $-0.49$ to $-0.82$, depleted with every agent; those parameters are therefore not supported. Keeping the stacking enhancement $f=1.5$, the data require $r=0.57$--$0.73$ in the columnar window for all four agents [Fig.~\ref{fig:condenseq}(d)] ($0.18$--$0.66$ in the liquid); keeping $r=0.8$, they require $f=1.03$--$1.34$, i.e.\ little stacking enhancement. In either reading H2A.Z loses more non-specific attraction than it gains in stacking. The H2A.Z-like mark of Sec.~\ref{sec:mixtures} takes the central value, $(1.5,0.65)$, which gives $\Delta s=-0.23$ to $-0.52$ in the liquid and $-0.46$ to $-1.20$ in the columnar window over the four agents; in the mixtures this minority is depleted 1.4--1.6-fold from the liquid and 1.7--1.9-fold from the crystal and advances ordering slightly (Sec.~\ref{sec:mixtures}). Because $r$ is fitted to these data, the agreement is not a test.

\paragraph{Combined marks.}
What the model adds to single numbers is how marks combine: the sites of a condensate differ in the contacts they offer, so two marks that weaken the same contacts compound at the same sites. We assign each mark to stacking (H4 tail) or to the rim (H3, H2A and H2B tails, and the DNA-contacting residues H3R42, H3T118 and H4R45), calibrate its scale on its own measured $\Delta s$, and predict the 27 members that combine marks: H3K4me3, H3K9me3 or H3K27me3 with each H4 acetylation, the combinations of polyacetylated tails, H3K18acK23ac, H3K4me3K27me3 and four double mutants. The baseline is uniform sites, where the $\ln K$ of the components add before the readout, so that it and the contact assignments use the same readout, Eq.~\eqref{eq:readout} [Fig.~\ref{fig:condenseq}(c); per member in Table~\ref{tab:perconstruct}]. In the columnar window the spermine RMSE is 0.35 for uniform sites (95\% bootstrap interval over members and replicates 0.20--0.50), against 0.33 (0.19--0.47) with H4 marks on stacking and the others on the rim, 0.33 (0.19--0.47) with every mark on the rim and 0.28 (0.17--0.39) with every mark on stacking. These intervals overlap; the paired differences from uniform sites do not include zero: $-0.023$ ($-0.040$ to $-0.006$), $-0.025$ ($-0.042$ to $-0.007$) and $-0.075$ ($-0.116$ to $-0.015$). The gains of the contact-resolved assignments are therefore small but consistent, and they come mainly from three members, the polyacetylated combinations H3/H4 (ID 35), H2A/H2B/H3 (ID 94) and H2A/H2B/H3/H4 (ID 93), whose measured $\Delta s$ level off near $-3$ (see below). Without them the spermine RMSE is 0.195 for uniform sites, 0.189 with H4 on stacking and the others on the rim, 0.188 with every mark on the rim, 0.181 with every mark on stacking and 0.206 for added $\Delta s$ (0.18--0.27 over the four agents), and the reductions from uniform sites shrink to 0.006--0.014 (0.005--0.025 over the four agents). With all 27 members the ranges over the four agents are 0.18--0.39 (every mark on stacking) and 0.19--0.50 (uniform sites). Adding the measured $\Delta s$ of the components instead gives 1.19 for spermine (0.77--1.42 over the four agents); that gap is the saturation of the readout, not the heterogeneity of the sites. Without the readout ($\Delta s=\ln K_X$), the spermine RMSE over all 27 members is 0.54 with every mark on stacking, 0.89 with H4 on stacking and the others on the rim, and 1.19 for uniform sites, which then coincide with added $\Delta s$; the two readouts bracket the comparison. In the liquid window, the assignments that put H4 marks on stacking alone cannot represent members containing H4K16ac or full H4 acetylation, because those lie below the floor of Fig.~\ref{fig:condenseq}(b), and at the lowest $\beta$ not even the other single acetylations; on the members that every assignment can represent, all predictions, added $\Delta s$ included, are within 0.10--0.22 of the data, close to the noise floor, and do not discriminate.

\paragraph{Several sites on one histone.}
A stricter test gives each neutralised tail lysine of histone $h$ the same weakening, $f$ or $r=1-a_hn_h$ for $n_h$ neutralised lysines, fits $a_h$ to the mean of that histone's single acetylations, and predicts the 14 other members whose only changes are neutralised tail residues: the polyacetylated tails and their combinations, H3K18acK23ac, the four H3 crotonylations, H3.3K27M and H4R17A,R19A. In the columnar window the spermine RMSE is 0.64 with every mark on stacking, 0.73 with H4 on stacking and the others on the rim, 0.77 with every mark on the rim, 0.81 for uniform sites and 3.53 for added $\Delta s$; over the four agents, 0.42--0.80 (stacking), 0.48--1.06 (uniform) and 2.70--4.67 (added). Without the readout the spermine values are 1.16 (stacking), 2.17 (H4 on stacking) and 3.53 (uniform sites and added). The gain of every mark on stacking over uniform sites, 0.18 (95\% interval 0.09--0.25), survives removal of IDs 35, 93 and 94 (0.13; 0.02--0.22). Three misses dominate. Acetylation of the four H2A tail lysines measures $-1.36$ against $-2.56$ to $-2.82$ predicted, so the H2A sites are not equivalent; the H4 R17A,R19A double mutant measures $-0.92$ against $-2.05$ to $-2.16$, so removing two arginine charges is not equivalent to two acetylations; and the members with two to four fully acetylated tails level off at $\Delta s\approx-3.0$, with a third of them left in the supernatant, where the model gives $-3.8$ to $-4.1$. The model has no co-sedimentation of non-condensing particles with the condensate, which would produce such a floor.

In summary, within the bounds set by the readout of Eq.~\eqref{eq:readout}, the dilute partition coefficient accounts for the size and the saturation of mark effects measured with three cations and a crowder, places the effect of H4-tail acetylation on stacking alone only for columnar-like condensates, and rejects stacking-enhanced parameters for H2A.Z in favour of a fitted rim scale. These comparisons are exploratory (Appendix~\ref{app:prereg}, item x).

\section{Discussion}
\label{sec:discussion}

\paragraph{Two contacts, two transitions.}
In this model, whether NCPs condense and how they order are set by different features of the contact map: condensation by the orientation average over all contacts, stacking included, and ordering, which occurs only on maps whose ground state is the columnar crystal, by features that the average does not capture. The orientation-averaged attraction, i.e.\ the quantity that a light-scattering measurement of $B_{22}$ would report, fixes the condensation temperature to a few percent when a non-specific contact exists. Order appears later, and a mean-field estimate does not capture when; a possible reason is that ordering depends on stacking compatibility, i.e.\ on how many stacking contacts can be satisfied together in the dense condensate, which the orientation average does not measure. This mirrors, for nucleosomes, the known distinction between affinity and specificity in patchy particles and proteins: the second virial coefficient sets the liquid--gas transition of patchy particles of given valence~\cite{FoffiSciortino2007}, crystallisation of open protein crystals is not predicted by it~\cite{HaxtonWhitelam2012}, and specificity widens the gap between crystallisation and the critical point~\cite{Dorsaz2012}.

\paragraph{Marks as moves in the contact space.}
A mark that scales the stacking contact by $f$ and the non-specific contacts by $r$ maps one point of the $(\es,\lambda,x)$ family onto another: in units of the marked particle's own stacking energy it has $\lambda'=\lambda r/f$ and its temperature axis is rescaled by $f$. A pure acetylated population ($f=0.25$, $r=0.9$) of a $\lambda=0.5$ map therefore behaves like a $\lambda\approx1.8$ map with four-fold weaker stacking. The mixtures add what the single-species family cannot: a stacking-weakened minority widens the liquid window, is depleted from the liquid, and collects at the boundary of the ordered domain rather than in solution. For the two marks studied, ordering shifts with the change in stacking, later for the stacking-weakened and slightly earlier for the H2A.Z-like minority, although both are depleted from the condensate.

\paragraph{Comparison with experiment and remaining predictions.}
The condensability library of Ref.~\cite{Park2025} tests part of what the model predicts (Sec.~\ref{sec:experiment}). H4-tail acetylation depletes a minority from the condensate with every ionic agent, by a factor of 3--6 for H4K16ac, between the model's liquid (1.4--3.2) and columnar (5--80) readout depletion factors $e^{-\Delta s}$, Eq.~\eqref{eq:readout}, for the H4K16ac-like mark (the condensate partition coefficient $K_X$ of Eq.~\eqref{eq:Kx} itself gives $1/K_X=1.4$--$3.3$ in the liquid and $6$--$580$ in the columnar window); the bulk coefficient $K$ of Sec.~\ref{sec:mixtures} gives 2--3 in the liquid. Two predictions fail. In the model, a change of the acidic patch that weakens stacking depletes the particle like H4-tail acetylation, but neutralising the patch raises condensability: the net charge of the particle, which the model does not contain, outweighs the loss of the stacking contact. The stacking-enhanced mark $(1.5,0.8)$ predicts near-neutral partitioning, but H2A.Z is depleted; the H2A.Z-like mark used in Sec.~\ref{sec:mixtures} is fitted to that measurement, so its depletion is not a test (Sec.~\ref{sec:experiment}). Statements that need spatial resolution are not yet tested. One is that a stacking-weakened minority is excluded far more strongly from ordered than from disordered condensates. Its adsorption at the crystal surface (Sec.~\ref{sec:surface}) suggests, though we have not simulated it, that where ordered and disordered regions coexist it is enriched at the boundaries of the ordered domains. Condensing the same library under conditions that give isotropic or columnar aggregates~\cite{Bertin2007} would test Fig.~\ref{fig:condenseq}(b) directly. Demixing of modified from unmodified chromatin observed so far requires readers~\cite{Gibson2019,Brennan2026}; these statements concern the intrinsic, reader-free part.

\paragraph{Limitations.}
(i)~Free NCPs only: there is no linker DNA, so array experiments, in which folding is intramolecular stacking, map only qualitatively. Chain connectivity is the next extension. (ii)~The lattice is a two-dimensional side view of a three-dimensional columnar phase; claims are signs, mechanisms and relative thresholds, not numbers. (iii)~The H4K16ac-like parameters $(f,r)$ are illustrative, and the H2A.Z-like rim scale is fitted to the condensability of H2A.Z nucleosomes (Sec.~\ref{sec:experiment}); neither is derived from structure, and the H2A.Z-like partitioning is a consequence of that fit, not a test of it. (iv)~The cross rule $J^{AB}=(J^{AA}+J^{BB})/2$ contains no demixing energy, so the absence of separate B domains is built in; non-additive cross terms would be needed to study genuine demixing. (v)~Measured crystal partition coefficients rest on few points; the Widom estimator carries that part. (vi)~The surface odds ratio is predicted in the dilute limit. Once the disc-exposed surface sites fill up ($\es\gtrsim10\,\kT$ here), the surface composition is set by how many such sites the crystal has, i.e.\ by its shape; at these temperatures particle positions are frozen in our runs while the species labels stay equilibrated, so the shape is the one the crystal had when it froze on cooling, and it differs between $N=500$ and $N=2000$. (vii)~The two disc faces are treated as equivalent ($J_{00}=J_{03}$), which excludes the lamellar phases that depend on front--back asymmetry~\cite{Mangenot2003}. (viii)~Particles have no net charge, and there is no reader binding and no co-sedimentation of non-condensing particles; the effects of acidic-patch neutralisation, ubiquitin and HP1$\alpha$ in Sec.~\ref{sec:experiment} are outside the model, and the $\beta$ at which a condensability experiment operates is not calibrated.

\section{Conclusion}
In a two-dimensional lattice model of nucleosome core particles with three contact energies (stacking, non-specific rim attraction and an orientation-blind disc--rim contact) we find the following.
\begin{enumerate}\setlength{\itemsep}{0pt}\setlength{\parsep}{0pt}
\item Stacking alone gives columns without condensation, at $\es\approx\kT\ln(1.76/\phi)$; rim attraction condenses them.
\item With a disc--rim contact, every map that forms columns condenses on cooling into a liquid-like condensate and orders into a columnar crystal later (in the repeat means at both densities and in 21 of 24 ramps; in the other three, all for $(\lambda,x)=(0.5,0.5)$, no grid point falls in its narrow disordered window); $(1,1)$ and $(2,1)$ condense and stay disordered, without columns. On cooling, ordering lags condensation by a factor of 1.1--3.3 in $\es/\kT$; for the host map $(\lambda,x)=(1,0.5)$ the factor is 1.6--1.8, and heating ramps from the crystal locate the ordering point within 1.2\% of cooling. For $(0.5,1)$, with the widest window (lag 2.3), runs at fixed $\beta$ from dispersed and crystalline starts converge to the same condensate; it is disordered up to at least $\beta=3.08$, and at $\beta=4.23$ it is partially aligned, in mobile domains, with axis correlations that grow with $N$. Ordering points and lags are threshold-dependent onsets ($\beta_{\rm axis}$ shifts by at most 13\% over the thresholds tested).
\item The orientation-averaged second virial coefficient predicts condensation without parameters, within 0--6\% for $x>0$ and 0--17\% over all 20 condensing cases, at the resolution of the scan; a mean-field energy balance does not predict ordering.
\item On the host map $(\lambda,x)=(1,0.5)$, a stacking-weakened minority leaves condensation unchanged, delays ordering (from $\beta_{\rm axis}=2.42$ to 2.98 at 25\%, $\phi=0.089$, on cooling and on heating), is depleted 2--3-fold from the liquid and about 20-fold from the crystal bulk, and adsorbs at the crystal surface. A stacking-enhanced minority whose rim scale is fitted to H2A.Z is depleted 1.4--1.6-fold from the liquid and 1.7--1.9-fold from the crystal and advances ordering slightly. Partition coefficients and the surface odds ratio follow from dilute substitution and a Widom identity-change estimator without fitting, the odds ratio up to finite surface capacity at the coldest points.
\item Against the condensability of 112 defined nucleosomes, mark effects respond proportionally to three cations and a crowder. With the same readout, assigning marks to stacking or rim contacts predicts combined marks better than uniform sites by a small but consistent margin: spermine RMSE 0.28--0.33 against 0.35, with overlapping intervals, and paired differences $-0.023$, $-0.025$ and $-0.075$, none of whose intervals includes zero. Three hyperacetylated members carry 63--73\% of the squared error; without them every prediction, uniform sites and added effects included, gives 0.18--0.21. Added single-mark effects give 1.19 (0.77--1.42 over the four agents); that gap comes from the saturating readout at a single titration point. Within the model, H4-tail acetylation acts on stacking alone only if the condensate offers about 1.7 stacking contacts per particle, and H2A.Z must lose more non-specific attraction than it gains in stacking.
\end{enumerate}
The mixture and condensability results use one host map, $(1,0.5)$; the floor in Fig.~\ref{fig:condenseq}(b) is computed on $(0.5,1)$. All results come from a two-dimensional side view and cooling ramps (checked by heating for the host map and by fixed-$\beta$ runs from two starts for the map with the widest window), and the stacking energies they imply are relative to the condensation point, not calibrated. The model fails where net charge, readers or co-sedimentation matter: acidic-patch neutralisation, ubiquitylation, HP1$\alpha$ and the plateau of the most acetylated members. The next steps are chain connectivity, which turns the free-particle results into predictions for arrays, and non-additive cross terms, which allow genuine demixing. Condensing the same library under conditions that give isotropic or columnar aggregates~\cite{Bertin2007} would test the stacking threshold directly.

\section*{Author declarations}
\paragraph{Conflict of interest.} The authors have no conflicts to disclose.

\paragraph{Author contributions.} Ramanand Singh Yadav: Data curation; Formal analysis; Investigation; Methodology; Writing -- original draft. Bijaya Pathak: Formal analysis; Writing -- original draft. Akshay Chauhan: Conceptualization; Formal analysis; Investigation; Methodology; Validation; Writing -- review \& editing.

\paragraph{Use of AI tools.} The authors used an AI tool (Claude, Anthropic) in this work; the authors checked all results and take full responsibility for the content.

\section*{Data availability}
{\raggedright The simulation and analysis code (with the random seeds stored with every snapshot; the code version is identified by the SHA-256 of the package source \texttt{src/sa}, \texttt{code\_sha256}, recorded with every run: the deposited \texttt{src/sa} has \texttt{899b5608\allowbreak 195360d7\allowbreak b45ac1c7\allowbreak ed71452a\allowbreak b81965c5\allowbreak e975f29f\allowbreak 54d4ece7\allowbreak be7106f5}, the version of the mixture, heating and fixed-$\beta$ runs, and the single-species ramps were run with \texttt{cb93a773\allowbreak e76f9f8b\allowbreak 3004bcd0\allowbreak 8597455a\allowbreak 0f2ca960\allowbreak 1618bbff\allowbreak 042a98ae\allowbreak f445d962}, whose frozen copy is deposited with their raw data), the processed data underlying every figure and table, the README with provenance and checksums of the external data, and the analysis records of Appendix~\ref{app:prereg} are deposited at Zenodo, \href{https://doi.org/10.5281/zenodo.25826404}{doi:10.5281/zenodo.25826404}. Software versions are fixed in the repository's lock file (NumPy 2.5.4, Numba 0.68.0, SciPy 1.18.1, Matplotlib 3.11.2). The condensability scores of Sec.~\ref{sec:experiment} are from GEO (GSE252941) and the composition of the library members from the Source Data of Ref.~\cite{Park2025}.\par}

\appendix
\renewcommand{\thefigure}{A\arabic{figure}}
\setcounter{figure}{0}
\renewcommand{\thetable}{A\arabic{table}}
\setcounter{table}{0}

\section{Validation of the Monte Carlo code}
\label{app:validation}
\paragraph{Single species.} For small systems, every state and every proposal of each move type was enumerated and the stationary flow computed from the real kernels; the relative deviation from the Boltzmann distribution is at the level of rounding error, and a control with the acceptance temperature changed by 10\% fails. Independent replicas reproduce exact-enumeration averages of energy and contact statistics in 18 of 18 cases with single-particle moves and 53 of 54 with cluster moves; the one exceedance did not recur with fresh replicas, as expected for about 1500 comparisons. For the isotropic map, gas densities in droplet states agree with the exact coexistence density of the triangular lattice gas to within the finite-droplet curvature correction.
\paragraph{Mixtures.} (V1)~With no B particle and no identity swaps the mixture code reproduces the single-species code bit for bit (lattice state, energy series and move counters over $10^6$ steps on three maps). (V2)~Exact stationarity for every move type including identity swaps: relative flow error $\le1.7\times10^{-14}$ (criterion $<10^{-12}$); controls with acceptance factor 1.1 give $1.8\times10^{-4}$--$2.9\times10^{-3}$, and a deliberately broken identity swap (asymmetric proposal) gives $3.2\times10^{-5}$ and $5.8\times10^{-4}$ (criterion $>10^{-6}$). On a $4\times4$ lattice every cluster swap overlaps, so swaps were tested at $L=5$ and 6. (V3)~Monte Carlo against exact enumeration in seven cases with all moves: $|z_E|\le1.43$, largest contact $|z|\le3.40$, total variation $\le0.0038$; four negative controls fail as required. (V4)~With $J^{AA}=J^{AB}=J^{BB}$ the energy distribution equals that of the single-species model ($|z|\le1.81$).
\paragraph{Widom estimator.} Flip energies agree with total-energy differences to $4\times10^{-14}$; on a perfect crystal the estimator equals $K_{\rm cr}$ to $7\times10^{-16}$; for $J=0$ and for identical species it is exactly 1; against exact enumeration in 36 small systems both estimator forms agree to $8\times10^{-15}$.

\section{Predictor benchmark on random interaction maps}
\label{app:randommaps}
\begin{figure}[h]
\centering
\includegraphics[width=\columnwidth]{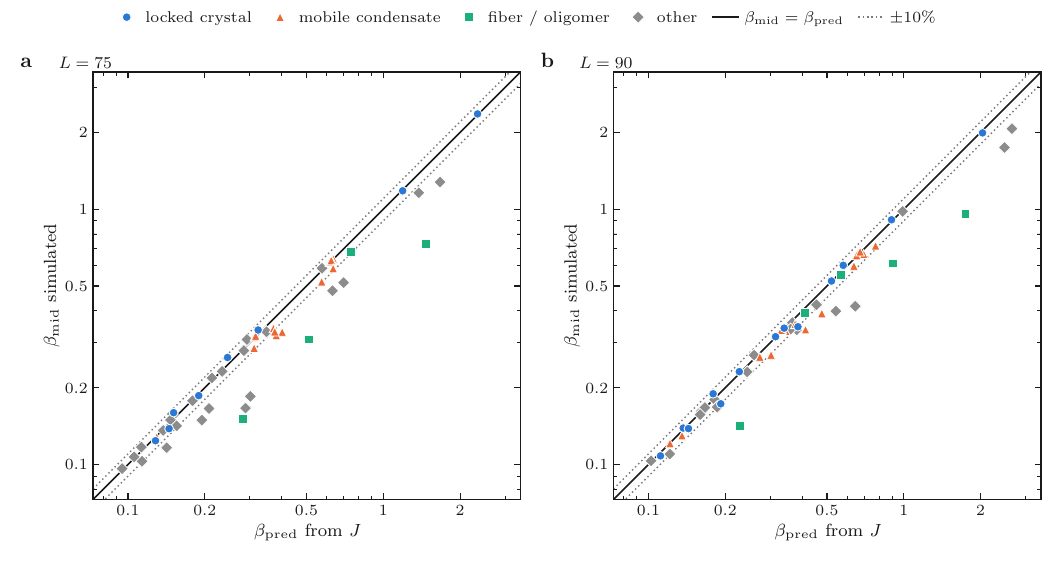}
\caption{\label{fig:oos}Random maps: simulated midpoint $\beta_{\rm mid}$ against the prediction $\beta_{\rm pred}$ of the frozen predictor for 54 new maps at $\phi=0.089$ (a) and 54 at $\phi=0.062$ (b), $N=500$. Solid: equality; dotted: $\pm10\%$.}
\end{figure}

\begin{figure}[h]
\centering
\includegraphics[width=\columnwidth]{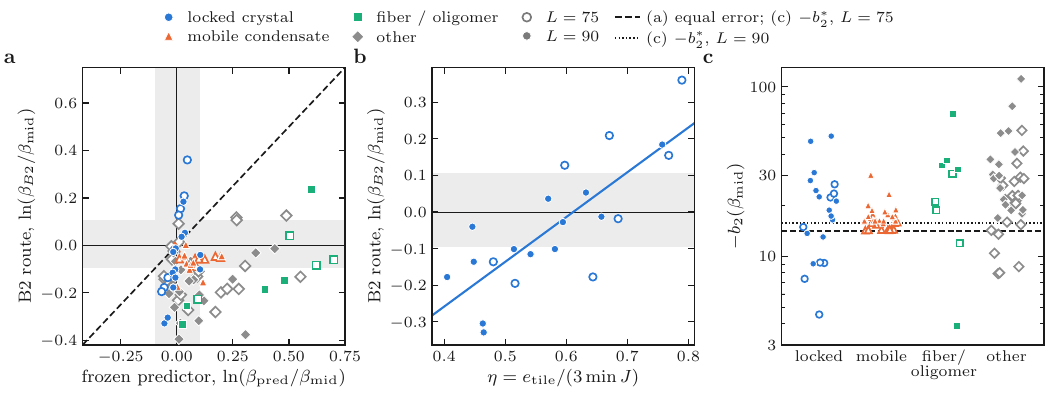}
\caption{\label{fig:b2}Random maps. (a)~Error $\ln(\bBtwo/\beta_{\rm mid})$ of the second-virial route against the error $\ln(\beta_{\rm pred}/\beta_{\rm mid})$ of the frozen predictor (the tiling route, with the lattice-gas route for ${\rm std}(J)<0.5$); (b)~error of the second-virial route on crystal-forming maps against $\eta$; (c)~$-b_2$ at the midpoint by group, with the isotropic lattice-gas values for the two densities.}
\end{figure}

Before the NCP study, the predictors were developed and tested on the random maps of Ref.~\cite{Koehler2024}, with 21 independent couplings drawn from $\mathcal N(\mu,\sigma)$. The frozen predictor (the tiling route, with $B$ and $C$ fitted once on ten crystal-forming maps, and the lattice-gas route for ${\rm std}(J)<0.5$) predicted the midpoint of assembly of 108 new maps at two densities not used in fitting (Fig.~\ref{fig:oos}) with a median error of 0.8--1.3\% for near-isotropic maps (lattice-gas route), 2.2--3.6\% for maps forming compact crystals, and 3.7--4.8\% over all binding maps, 72--80\% of which were within 10\%; it fails for fibres and oligomers (median 32--43\%). The zero-parameter second-virial route of Eq.~\eqref{eq:b2} gives 1.2--4.4\% on liquid-like (mobile) condensates but 11--17\% on crystals; its crystal error correlates with the fraction of the strongest-contact energy realised by the ground state, $\eta=e_{\rm tile}/(3\min J)$ (Pearson $+0.80$, 95\% interval $0.59$--$0.91$, $n=21$; Fig.~\ref{fig:b2}). Applied to the NCP maps, the frozen predictor misroutes 18 of the 20 NCP conditions (it uses the lattice-gas route for ${\rm std}(J)<0.5$, which is meaningless when most entries vanish); we therefore report the tiling and $b_2$ routes separately in the main text.

\section{Analysis record}
\label{app:prereg}
For each set of runs (the single-species NCP scans, the mixtures and the size check) the observables, the zero-parameter predictions and the comparison rules were recorded before the runs. Analyses added after the data were seen are listed below as post hoc. Every analysis is post-processing of the stored configurations, and no run was repeated or extended for it, with two exceptions: after a pre-submission reading, the H2A.Z-like mixtures were run again with fitted parameters and heating ramps were added (item xii); and after review, runs at fixed $\beta$ were added for the map $(0.5,1)$ (item xiii). For these runs the predictions or decision rules were written to a dated pre-run record before they were launched.

\paragraph{Recorded before the runs.} The observables and state thresholds of Sec.~\ref{sec:model} (except the $5\%$ column condition); the estimates $\bBtwo$, $\beta_{\rm tile}$ and $\beta_{\rm 1D}$; $K_{\rm MF}$ and $K_{\rm cr}$ for the mixtures, compared as $\ln(K/K_{\rm pred})$; the B--B contact and pure-B-column statistics; and the size-check observables $\Gamma$, $E$ and $q_B$ with two predictions for them.

\paragraph{Outcomes of the recorded predictions.} (i)~A hypothesis recorded before the mixture runs, that H4K16ac-like B would co-condense with $K\approx1$ and be expelled only on ordering, is not supported; the mean-field value recorded with it ($K_{\rm MF}=0.41$--$0.52$, computed before the runs at the points of the pure-A liquid window; over the mixtures' window Table~\ref{tab:K} gives $0.30$--$0.52$) already predicted the observed depletion. (ii)~Of the size-check predictions, $\Gamma$ independent of $N$ and $q_B\propto N^{-1/2}$ both missed (ratios $1.15$ and $0.61$), for the reason given in Sec.~\ref{sec:surface}; $E$, recorded as the $N$-independent quantity if the surface is in the proportional (Henry) regime, changed by 7\%. (iii)~Two recorded rules were ill-posed. The dilute cut (bulk B fraction $\le0.2$) lies below $x_B=0.25$, so H2A.Z-like B at $x_B=0.25$ has a dilute value at only one liquid point per density and none in the crystal, and most H4K16ac-like points at $\phi=0.20$, $x_B=0.25$ are excluded; Table~\ref{tab:K} reports $x_B=0.1$. The shuffle test for runs of pure-B columns counted ties against the observation and, at $x_B=0.1$, most snapshots have no such run either observed or shuffled, so it cannot discriminate. A tie-aware version (post hoc) finds more pure-B runs than random for H2A.Z-like B (in the crystal window 10--12\% of B at $x_B=0.1$, against 2\% for random labels) and fewer for H4K16ac-like B. At most 12\% ($x_B=0.1$) and 20\% ($x_B=0.25$) of B sits in pure-B stacks of three or more.

\paragraph{Post hoc analyses.} (iv)~The mean-field ordering condition $3u(\beta)=\beta|e_{\rm tile}|$ (Sec.~\ref{sec:whatpredicts}). (v)~The location of B (surface or gas) and the Widom estimator, Eqs.~\eqref{eq:widom} and \eqref{eq:Epred}. (vi)~The $5\%$ column condition for the axis order, added after Fig.~\ref{fig:states} showed isolated ``columnar crystal'' and ``transition'' points for $(\lambda,x)=(2,1)$, where the axis order was computed over at most $2\%$ of particles in columns. Checked ramp by ramp on all 78 single-species ramps, it changes labels only in the six $(2,1)$ ramps (4--7 points each) and removes their spurious $\beta_{\rm axis}$, which Table~\ref{tab:cond} already omitted. (vii)~For $\beta\ge10.6$: the finite-capacity correction, Eq.~\eqref{eq:EFD}, the site-occupation test based on Eq.~\eqref{eq:linear}, the acceptance analysis and the classification of surface sites (Appendix~\ref{app:saturation}); and the stacking-contact counts in the liquid (Sec.~\ref{sec:mixtures}). (viii)~The second-virial analysis of the random maps (Fig.~\ref{fig:b2}). (ix)~The configurations of Fig.~\ref{fig:snapshots}, from separate short runs not used for any number. (x)~The comparison with Ref.~\cite{Park2025} (Sec.~\ref{sec:experiment}), on the stored pure-A configurations, made after the data were seen. The stacking-enhanced mark $(1.5,0.8)$ was the first choice for H2A.Z-like B; this comparison led to the fitted rim scale of item (xii a). The mapping, Eqs.~\eqref{eq:Kx}--\eqref{eq:readout}, the channel assignments and the two reference predictions (uniform sites, added $\Delta s$) were set before predictions were computed. After the first evaluation, the comparison of channel assignments in the liquid window was restricted to the members every assignment can represent: the stacking-only assignments cannot represent some members there, and an RMSE over the remaining ones had favoured them. (xi)~After a pre-submission reading: the no-readout bound, the bootstrap intervals over members and replicates and the comparison without IDs 35, 93 and 94 (Sec.~\ref{sec:experiment}), the probe ratio of ``One energy scale per agent'', and the per-repeat spread of Table~\ref{tab:cond}. (xii)~Runs added after the same reading, post hoc with respect to the original record, each with predictions recorded before it was run. (a)~The H2A.Z-like mixtures with $(f,r)=(1.5,0.65)$, the rim scale fitted to the condensability of H2A.Z (Sec.~\ref{sec:experiment}): the code, grid, moves and sweeps of the original mixtures, new seeds, 12 ramps. They replace 12 ramps with the first choice $(1.5,0.8)$, which gave a nearly neutral minority ($K=0.87$--$0.95$ in the liquid, $0.99$--$1.21$ in the crystal) and $\beta_{\rm axis}=2.22$--$2.37$. Recorded predictions and outcomes: condensation within one grid step of pure A, numerically $1.55$, $1.59$ ($\phi=0.089$) and $1.37$, $1.41$ ($\phi=0.20$), measured $1.55$, $1.58$ and $1.37$, $1.41$; ordering at $x_B=0.1$ within one grid step of pure A, met ($-5$\% and $-4$\%); liquid $K$ within $\pm15$\% of $K_{\rm Widom}=0.55$, met at $\phi=0.089$ ($0.62$) and missed at $\phi=0.20$ ($0.72$); crystal $K$ within $\pm30$\% of $K_{\rm cr}=0.55$--$0.61$, met ($0.54$, $0.58$); surface odds ratio about 2 in the crystal window, met ($1.8$--$2.1$). The composition-weighted second-virial comparison for the H4K16ac-like mixtures (Sec.~\ref{sec:mixtures}) was made after their data were seen. (b)~Heating ramps from the crystal for the host map at both densities and for H4K16ac-like B at $x_B=0.25$, $\phi=0.089$, 9 ramps. The recorded rule, an ordering point on heating within one grid step of cooling, is met in all three cases ($-0.8$\%, $-1.2$\%, $+0.1$\%); the recorded expectation that melting on heating would not lie above the cooling ordering point held for pure A and not for the mixture ($+0.1$\%, inside the per-repeat spread). (c)~The floor of Fig.~\ref{fig:condenseq}(b) on the stored $(0.5,1)$ configurations (Sec.~\ref{sec:experiment}); no prediction was recorded before these numbers were computed. Per-titration scores for applying Eq.~\eqref{eq:readout} at each titration point were sought and are not deposited. (xiii)~Runs at fixed $\beta$ on $(\lambda,x)=(0.5,1)$, $\phi=0.089$, added after review (36 runs, Appendix~\ref{app:eqtest}), post hoc with respect to the original record; their observables and decision rules were recorded before they were run, with every classification made at $N=2000$ and $N=500$ as a finite-size check. Recorded outcomes: \emph{converged} if the two starts agree within $3\sqrt{\sigma_a^2+\sigma_b^2}$ in largest-cluster fraction and in global axis order and no repeat drifts in its second half, and \emph{history dependence} otherwise; \emph{columnar crystal in equilibrium} if converged with global axis order $\ge0.9$; \emph{disordered condensate} if converged and dense, with axis order $<0.6$, $\xi/R<0.5$ and a single low peak in the local-alignment histogram; \emph{polycrystal} if converged with low global axis order and high local alignment; and \emph{unclassified} if converged and dense with low global order but failing the $\xi/R$ or the histogram test. Outcomes: converged at all three $\beta$; disordered condensate at $\beta=2.36$ and $3.08$; polycrystal as the rule output at $\beta=4.23$. A domain-dynamics analysis, post hoc with its reading rule fixed before it was run (autocorrelation of the axis order parameter, site-by-site axis overlap, identity of the majority axis), then found mobile rather than static domains: at $1.8\times10^6$ sweeps the autocorrelation is 0.01 and the overlap 0.03, and all three axes alternate as the majority in every run. On that basis the state at $\beta=4.23$ is reported as partially aligned, in mobile domains, with axis correlations that grow with $N$; the decision rules were not changed. The threshold sensitivity of $\beta_{\rm cond}$, $\beta_{\rm axis}$ and the lag (Sec.~\ref{sec:whatpredicts}) is a post hoc analysis of the stored ramps. (xiv)~After a later reading, on stored outputs only: uniform sites as the baseline of the combined-mark comparison, with the bootstrap intervals of item (xi) for every assignment [Sec.~\ref{sec:experiment}, Fig.~\ref{fig:condenseq}(c)], and the per-member errors of Table~\ref{tab:perconstruct}; and Fig.~\ref{fig:eqtest}(b) and (d) shown again as Fig.~\ref{fig:orderparams}(d,e). (xv)~After the same reading, on stored configurations only: the dilute Widom weights of three guests by surface site class on the maps $(0.5,1)$ and $(1,0.5)$ (Sec.~\ref{sec:surface}, Appendix~\ref{app:siteclass}), and two controls requested after this main result, a guest identical to the host, $(1,1)$, and a stacking-enhanced guest, $(1.5,1)$, whose negative selectivity was predicted before it was computed; the guests and site classes were specified before the analysis; the $\beta$ points follow a stated rule (log-midpoint of each liquid window; $1.5\times$ the first crystal $\beta$). The spread is reported as the range over the three repeats.

\paragraph{Equilibration of the species.} Crystal configurations are not frozen with respect to species: identity swaps relabel B throughout the crystal window (the overlap of B sites between the first and last crystal-window snapshot of a ramp is 0--0.21, about the random level), and at $\beta\ge10.6$ the B labels follow the equilibrium occupation for the instantaneous geometry (Appendix~\ref{app:saturation}). The surface enrichment is therefore an equilibrium composition for the given crystal.

\section{Surface saturation at high stacking energy}
\label{app:saturation}
For $\beta\ge10.6$ (four points, $\es\gtrsim10\,\kT$) the dilute prediction exceeds the measured $E$ by factors of 1.8--5.4 at $N=500$ and 1.2--18 at $N=2000$. The cause is saturation of the surface, not B trapped in the bulk. First, the species are in equilibrium on the crystal they occupy. By Eq.~\eqref{eq:linear}, for given positions and orientations the sites are independent, and site $i$ holds B with probability $p_i=[1+e^{\beta h_i-\mu}]^{-1}$, with $\mu$ fixed by $\sum_ip_i=N_B$. Evaluated on each stored mixture configuration, this gives 9.8, 5.7, 2.5 and 0.8 bulk B per configuration at $N=500$ against 10.1, 5.2, 2.3 and 0.6 observed, and 80.6, 68.1, 57.7 and 54.8 at $N=2000$ against 81.7, 68.1, 57.6 and 55.3, all well within the predicted spread (standard deviation 0.9--3.1 and 7--9 B per configuration). A bulk B has the largest $h_i$ of all sites, so identity swaps that move it are accepted with probability 0.98--1.00, and between $1.3\times10^3$ and $6\times10^4$ bulk-to-surface swaps are accepted per $\beta$ point and ramp, balanced by the reverse flow. What is frozen is the geometry: teleports are accepted with probability at most $1.0\times10^{-5}$, and rotations almost only as the energy-neutral $180^\circ$ flip. Second, almost all of $\langle w\rangle_{\rm surf}$ comes from one kind of site. Surface sites with an exposed disc face, where B has at most one stacking contact to weaken instead of two, make up 69\% of the surface of the $N=500$ crystal but carry 99.0--99.97\% of its Widom weight; sites with only rim faces exposed bind B at most $e^{0.1\beta}$ times more strongly than the bulk. In the mixtures the disc-exposed sites are 71--93\% ($N=500$) and 85--99.5\% ($N=2000$) occupied by B, the rim-only sites 1--11\%. With the pure-A surface and the measured bulk fraction, Eq.~\eqref{eq:EFD} gives $E_{\rm FD}=42$, 104, 298 and 1260 against the measured $E=45$, 116, 318 and 1330 at $N=500$ (dilute: 79, 234, 1070 and 7210). At $N=2000$ it gives 33--95, two to four times too low, because the larger crystal has a different surface: 88--93\% of its surface sites are disc-exposed. Its 138--145 such sites cannot hold all 200 B, and 55--82 B per configuration remain in the bulk ($y_{\rm bulk}=0.030$--$0.044$). The occupation $p_i$ computed on this crystal's own configurations gives $E=70$, 139, 315 and 428 against 66, 139, 317 and 404 measured.

\section{Fixed-$\beta$ test of the widest window}
\label{app:eqtest}
\paragraph{Runs.} The map is $(\lambda,x)=(0.5,1)$ at $\phi=0.089$, with $N=500$ ($L=75$) and $N=2000$ ($L=150$), at $\beta=2.360$, $3.076$ and $4.228$, points of the cooling grid inside the window. Each $\beta$ is run from two starts, three repeats each with different seeds: a dispersed start, and a single-domain columnar crystal of $N-n_g$ particles (axis order 1) with $n_g$ isolated gas particles, where $n_g$ follows the gas fraction measured on cooling at $N=500$ (190, 34 and 4 at $N=500$; 762, 137 and 14 at $N=2000$). Moves and block length are those of the ramps: 100 segments of 5 unrecorded and 5 recorded blocks of $7200N$ attempted moves each ($7.2\times10^6$ sweeps), with 500 stored configurations, of which the second half is analysed. The sweeps are sampling time only. Errors are standard errors over repeats, floored by the pooled within-run block error.

\paragraph{Observables.} In the largest cluster: the axis correlation $C(r)=\langle\delta(a_i,a_j)\rangle-1/3$ over pairs at distance $r$, with $\xi$ from a fit of $Ae^{-r/\xi}$ over $1\le r\le R$, where $R$ is the radius of the disc of equal area; the lateral alignment of each particle, the fraction of its occupied lateral neighbours with the same axis (1/3 for random axes, 1 in the crystal); and the axis order of random axes for the measured column lengths.

\begin{table*}[t]
\caption{\label{tab:eqtest}Fixed-$\beta$ test of $(\lambda,x)=(0.5,1)$, $\phi=0.089$: second-half means over both starts and all repeats at $N=2000$, with $N=500$ in brackets. Random: axis order of random axes for the measured column lengths. State at $\beta=4.23$: rule output ``polycrystal'', relabelled after the domain-dynamics analysis (Appendix~\ref{app:prereg}, item xiii).}
\centering
\footnotesize
\begin{tabular}{lcccccl}
\toprule
$\beta$ & largest-cluster fraction & axis order & random & $\xi$ & $\xi/R$ & state \\
\midrule
2.36 & 0.65 [0.63] & 0.363 [0.392] & 0.360 [0.388] & 0.68 [0.67] & 0.04 [0.07] & disordered condensate \\
3.08 & 0.93 [0.93] & 0.367 [0.399] & 0.359 [0.385] & 0.98 [0.97] & 0.04 [0.09] & disordered condensate \\
4.23 & 0.99 [0.99] & 0.508 [0.530] & 0.370 [0.398] & 7.5 [4.2] & 0.32 [0.36] & partially aligned, mobile domains \\
\bottomrule
\end{tabular}
\end{table*}

\begin{figure*}[t]
\centering
\includegraphics[width=\textwidth]{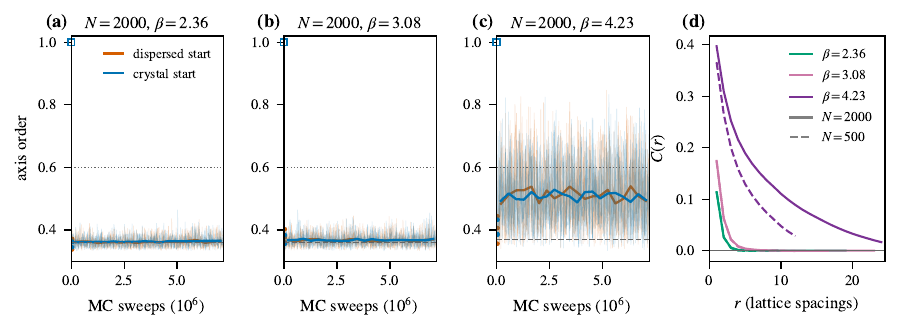}
\caption{\label{fig:eqtest}Fixed-$\beta$ test of the window of $(\lambda,x)=(0.5,1)$, $\phi=0.089$. (a--c)~Global axis order at $N=2000$ against Monte Carlo sweeps (sampling time). Thin lines: every configuration of the three repeats of each start; thick lines: means over blocks of 25 configurations and over repeats; open square: axis order of the crystal start (1.00); dots: first stored configuration; dashed: value for random axes; dotted: threshold 0.6 of the label ``disordered condensate''. (d)~Axis correlation $C(r)$ in the largest cluster, second half, at $N=2000$ (solid) and $N=500$ (dashed). Panels (b) and (d) are also shown as Fig.~\ref{fig:orderparams}(d,e).}
\end{figure*}

\paragraph{Results.} At every $\beta$ the two starts agree (Table~\ref{tab:eqtest}, Fig.~\ref{fig:eqtest}): at $N=2000$ by at most 0.0022 in largest-cluster fraction and 0.0015 in axis order, against limits of 0.0003--0.0033 and 0.0029--0.018, and at $N=500$ by at most 0.006 and 0.002, against 0.001--0.014 and 0.006--0.021. No repeat drifts. As controls, the lateral alignment of the crystal start lies entirely in the top bin of the histogram, and the same geometry with random axes has a mean of 0.33; in the converged state the mean is 0.41, 0.47 and 0.71 at the three $\beta$ ($N=2000$). At $\beta=2.36$ and $3.08$, $\xi$ does not change with $N$ and the axis order falls to the random value as $N$ grows. At $\beta=4.23$, $\xi$ grows with $R$, the largest axis domain stays about 40\% of the cluster (7 domains of at least 10 particles at $N=500$, 16 at $N=2000$), and the excess of axis order over the random value is unchanged (0.13 and 0.14); two sizes do not fix how $\xi$ scales. At this $\beta$ and $N=2000$, the autocorrelation of the axis order parameter $m=\sum_a p_a e^{2\pi i a/3}$, with $p_a$ the fraction of column particles of the largest cluster with axis $a$, is 0.24 after $7.2\times10^3$ sweeps and 0.07 after $7.2\times10^4$, and stays within $\pm0.05$ of zero at longer lags; the site-by-site axis overlap above its random value is 0.09 and 0.03 after $7.2\times10^3$ and $1.8\times10^6$ sweeps; and in the 20\% of configurations with axis order $\ge0.6$ each of the three axes is the majority in 22--49\% of them, in every run.

\section{Combined marks per member}
\label{app:perconstruct}
Table~\ref{tab:perconstruct} lists the error of every combined-mark prediction of Sec.~\ref{sec:experiment} (spermine, columnar window, median prediction over the 12 points of both densities, readout of Eq.~\eqref{eq:readout}). The three polyacetylated combinations, IDs 35, 93 and 94, carry 63--73\% of the squared error of uniform sites and the three assignments; for the members that combine H4K16ac with an H3 trimethylation (IDs 11, 18, 25) every model, added $\Delta s$ included, predicts a $\Delta s$ more negative than measured, by 0.43--0.51. This is a known anomaly of the data: each of these combinations is less depleted than H4K16ac alone ($-1.19$ to $-1.31$ against $-1.51$), although each H3 trimethylation alone is depleted ($-0.16$ to $-0.29$), and neither added effects nor any assignment of marks to contacts produces a combination less depleted than one of its components.

\begin{table*}[t]
\caption{\label{tab:perconstruct}Combined-mark predictions per member (post hoc; Appendix~\ref{app:prereg}, item xiv): measured spermine $\Delta s$ and error (predicted minus measured) for uniform sites and the three assignments of marks to contacts, all with the readout of Eq.~\eqref{eq:readout}; median prediction over the 12 points of the columnar window. KpolyAc: all tail lysines of that histone acetylated. Bold: IDs 35, 93 and 94. The aggregate rows are the RMSE of Sec.~\ref{sec:experiment}.}
\centering
\footnotesize
\setlength{\tabcolsep}{4pt}
\begin{tabular}{r>{\raggedright\arraybackslash}p{7.6cm}ccccc}
\toprule
ID & member & \shortstack{measured\\$\Delta s$} & \shortstack{uniform\\sites} & \shortstack{H4 on stacking,\\others on rim} & \shortstack{all\\on rim} & \shortstack{all on\\stacking} \\
\midrule
8 & H3K4me3/\allowbreak H4K5ac & $-1.26$ & $+0.04$ & $+0.04$ & $+0.04$ & $+0.05$ \\
9 & H3K4me3/\allowbreak H4K8ac & $-1.20$ & $+0.05$ & $+0.06$ & $+0.06$ & $+0.06$ \\
10 & H3K4me3/\allowbreak H4K12ac & $-1.27$ & $+0.05$ & $+0.06$ & $+0.06$ & $+0.07$ \\
11 & H3K4me3/\allowbreak H4K16ac & $-1.19$ & $-0.47$ & $-0.46$ & $-0.46$ & $-0.45$ \\
12 & H3K4me3/\allowbreak H4K20ac & $-1.09$ & $+0.03$ & $+0.03$ & $+0.03$ & $+0.04$ \\
13 & H3K4me3/\allowbreak H4KpolyAc & $-2.66$ & $-0.07$ & $-0.05$ & $-0.05$ & $-0.04$ \\
15 & H3K9me3/\allowbreak H4K5ac & $-1.24$ & $-0.06$ & $-0.06$ & $-0.06$ & $-0.04$ \\
16 & H3K9me3/\allowbreak H4K8ac & $-1.26$ & $+0.03$ & $+0.03$ & $+0.03$ & $+0.04$ \\
17 & H3K9me3/\allowbreak H4K12ac & $-1.29$ & $-0.02$ & $-0.01$ & $-0.01$ & $0.00$ \\
18 & H3K9me3/\allowbreak H4K16ac & $-1.25$ & $-0.49$ & $-0.48$ & $-0.48$ & $-0.46$ \\
19 & H3K9me3/\allowbreak H4K20ac & $-1.16$ & $+0.01$ & $+0.02$ & $+0.02$ & $+0.03$ \\
20 & H3K9me3/\allowbreak H4KpolyAc & $-2.63$ & $-0.16$ & $-0.14$ & $-0.14$ & $-0.12$ \\
22 & H3K27me3/\allowbreak H4K5ac & $-1.35$ & $0.00$ & $+0.01$ & $+0.01$ & $+0.03$ \\
23 & H3K27me3/\allowbreak H4K8ac & $-1.25$ & $-0.03$ & $-0.03$ & $-0.03$ & $-0.01$ \\
24 & H3K27me3/\allowbreak H4K12ac & $-1.29$ & $-0.06$ & $-0.05$ & $-0.05$ & $-0.04$ \\
25 & H3K27me3/\allowbreak H4K16ac & $-1.31$ & $-0.47$ & $-0.46$ & $-0.46$ & $-0.43$ \\
26 & H3K27me3/\allowbreak H4K20ac & $-1.19$ & $-0.01$ & $0.00$ & $0.00$ & $+0.01$ \\
27 & H3K27me3/\allowbreak H4KpolyAc & $-2.66$ & $-0.16$ & $-0.14$ & $-0.14$ & $-0.11$ \\
\textbf{35} & \textbf{H3KpolyAc/\allowbreak H4KpolyAc} & $\mathbf{-3.00}$ & $\mathbf{-0.68}$ & $\mathbf{-0.58}$ & $\mathbf{-0.57}$ & $\mathbf{-0.44}$ \\
\textbf{94} & \textbf{H2AKpolyAc/\allowbreak H2BKpolyAc/\allowbreak H3KpolyAc} & $\mathbf{-3.10}$ & $\mathbf{-0.88}$ & $\mathbf{-0.78}$ & $\mathbf{-0.78}$ & $\mathbf{-0.60}$ \\
\textbf{93} & \textbf{H2AKpolyAc/\allowbreak H2BKpolyAc/\allowbreak H3KpolyAc/\allowbreak H4KpolyAc} & $\mathbf{-2.99}$ & $\mathbf{-1.11}$ & $\mathbf{-1.08}$ & $\mathbf{-1.07}$ & $\mathbf{-0.88}$ \\
41 & H3K18acK23ac & $-0.95$ & $-0.21$ & $-0.20$ & $-0.20$ & $-0.18$ \\
61 & H3K4me3K27me3 & $-0.33$ & $-0.12$ & $-0.12$ & $-0.12$ & $-0.11$ \\
95 & H3R42A/\allowbreak H4R45A & $0.18$ & $-0.24$ & $-0.24$ & $-0.24$ & $-0.24$ \\
96 & H3T118H/\allowbreak H4R45A & $0.07$ & $-0.12$ & $-0.12$ & $-0.12$ & $-0.12$ \\
97 & H3R42A/\allowbreak H4R17A,R19A & $-0.89$ & $0.00$ & $0.00$ & $0.00$ & $0.00$ \\
98 & H3T118H/\allowbreak H4R17A,R19A & $-1.02$ & $+0.15$ & $+0.15$ & $+0.15$ & $+0.15$ \\
\midrule
\multicolumn{3}{l}{RMSE, all 27} & $0.354$ & $0.331$ & $0.329$ & $0.279$ \\
\multicolumn{3}{l}{RMSE, without IDs 35, 93, 94} & $0.195$ & $0.189$ & $0.188$ & $0.181$ \\
\bottomrule
\end{tabular}
\end{table*}

\section{Surface site classes}
\label{app:siteclass}
The stacking-only selectivity is positive in every repeat, in all 24 cases (two maps, two windows, three points per window, two densities; smallest single-repeat value $+0.17$). This analysis is post hoc (Appendix~\ref{app:prereg}, item xv) and uses the stored configurations of the single-species cooling ramps only. The two maps have stacking energy $-\es$ and disc--rim energy $-0.5\,\es$ and differ in the rim--rim energy ($-0.5\,\es$ for $(0.5,1)$, $-\es$ for $(1,0.5)$). Condensate sites (bonded clusters of at least 50 particles) are interior if all six neighbours are occupied and surface otherwise; a surface site is disc-exposed if at least one of the two lattice directions faced by the resident particle's disc faces is empty, and rim-only otherwise. For a guest $(f,r)$, $w_i$ is the Widom weight of Eq.~\eqref{eq:widom} with $e_B$ replaced by $e_X$ of Eq.~\eqref{eq:eX}, and $\langle w\rangle_c$ is its average over the sites of class $c$ in the 15 configurations (three repeats of five) at one $\beta$. These are dilute-limit weights; finite surface capacity, Eq.~\eqref{eq:EFD}, is not included. In each map's liquid window we take the grid point nearest the logarithmic midpoint, and in its crystal window the point nearest 1.5 times the first crystal $\beta$, because the upper end of that window is the end of the ramp. The spread given is the range over the three repeats (smallest and largest single-repeat estimate), not a confidence interval. Over all 24 cases, which add two further points in each window (a quarter and three quarters of the way across the liquid window in $\ln\beta$; 1.2 and 2.0 times the first crystal $\beta$) and $\phi=0.20$, the selectivity of the stacking-only guest is $+0.18$ to $+3.24$, and that of the non-specific-only guest is $-0.13$ to $+0.06$. As a control, a guest identical to the host, $(f,r)=(1,1)$, gives zero at every site class in all 24 cases. The stacking-enhanced guest $(1.5,1)$ was computed at the four main points at $\phi=0.089$ only (Table~\ref{tab:siteclass}); its selectivity is negative in every repeat.

\begin{table*}[t]
\caption{\label{tab:siteclass}Site-class preference $\ln(\langle w\rangle_c/\langle w\rangle_{\rm int})$ of four dilute guests on stored pure-A configurations, $\phi=0.089$ (post hoc; Appendix~\ref{app:prereg}, item xv). Liquid: point nearest the logarithmic midpoint of the window; crystal: point nearest 1.5 times the first crystal $\beta$. Sites: disc-exposed, rim-only and interior sites in the 15 configurations. Selectivity: disc-exposed minus rim-only preference. In brackets: range over the three repeats (smallest and largest single-repeat estimate).}
\centering
\footnotesize
\setlength{\tabcolsep}{5pt}
\begin{tabular}{llllccc}
\toprule
map & window & sites & guest $(f,r)$ & disc-exposed & rim-only & selectivity \\
\midrule
$(0.5,1)$ & liquid, $\beta=3.08$ & 844/821/5320 & $(0.25,1)$ stacking only & $+0.39$ ($+0.36$, $+0.42$) & $+0.01$ ($-0.03$, $+0.05$) & $+0.38$ ($+0.37$, $+0.39$) \\
 & &  & $(1,0.9)$ non-specific only & $+0.16$ ($+0.16$, $+0.17$) & $+0.11$ ($+0.11$, $+0.12$) & $+0.05$ ($+0.05$, $+0.06$) \\
 & &  & $(0.25,0.9)$ combined & $+0.58$ ($+0.55$, $+0.61$) & $+0.12$ ($+0.08$, $+0.15$) & $+0.46$ ($+0.46$, $+0.47$) \\
 & &  & $(1.5,1)$ stacking enhanced & $-0.41$ ($-0.43$, $-0.38$) & $+0.03$ ($0.00$, $+0.07$) & $-0.44$ ($-0.45$, $-0.43$) \\
\addlinespace
$(0.5,1)$ & crystal, $\beta=7.99$ & 617/585/6298 & $(0.25,1)$ stacking only & $+2.97$ ($+2.91$, $+3.05$) & $+0.75$ ($+0.45$, $+1.05$) & $+2.22$ ($+1.86$, $+2.50$) \\
 & &  & $(1,0.9)$ non-specific only & $+0.27$ ($+0.27$, $+0.28$) & $+0.35$ ($+0.34$, $+0.35$) & $-0.07$ ($-0.08$, $-0.07$) \\
 & &  & $(0.25,0.9)$ combined & $+3.29$ ($+3.23$, $+3.35$) & $+1.02$ ($+0.78$, $+1.30$) & $+2.26$ ($+1.93$, $+2.49$) \\
 & &  & $(1.5,1)$ stacking enhanced & $-2.02$ ($-2.02$, $-2.01$) & $-0.05$ ($-0.06$, $-0.04$) & $-1.97$ ($-1.98$, $-1.96$) \\
\addlinespace
$(1,0.5)$ & liquid, $\beta=1.81$ & 1167/657/4280 & $(0.25,1)$ stacking only & $+0.39$ ($+0.36$, $+0.41$) & $+0.13$ ($+0.11$, $+0.15$) & $+0.27$ ($+0.24$, $+0.30$) \\
 & &  & $(1,0.9)$ non-specific only & $+0.13$ ($+0.13$, $+0.14$) & $+0.09$ ($+0.09$, $+0.10$) & $+0.04$ ($+0.04$, $+0.05$) \\
 & &  & $(0.25,0.9)$ combined & $+0.54$ ($+0.51$, $+0.55$) & $+0.21$ ($+0.20$, $+0.23$) & $+0.33$ ($+0.30$, $+0.36$) \\
 & &  & $(1.5,1)$ stacking enhanced & $-0.32$ ($-0.33$, $-0.30$) & $-0.06$ ($-0.08$, $-0.05$) & $-0.26$ ($-0.28$, $-0.24$) \\
\addlinespace
$(1,0.5)$ & crystal, $\beta=3.78$ & 836/397/6263 & $(0.25,1)$ stacking only & $+1.55$ ($+1.55$, $+1.55$) & $+0.28$ ($+0.21$, $+0.34$) & $+1.28$ ($+1.21$, $+1.34$) \\
 & &  & $(1,0.9)$ non-specific only & $+0.26$ ($+0.26$, $+0.26$) & $+0.29$ ($+0.28$, $+0.30$) & $-0.03$ ($-0.04$, $-0.01$) \\
 & &  & $(0.25,0.9)$ combined & $+1.82$ ($+1.82$, $+1.83$) & $+0.54$ ($+0.46$, $+0.61$) & $+1.29$ ($+1.22$, $+1.36$) \\
 & &  & $(1.5,1)$ stacking enhanced & $-0.97$ ($-0.98$, $-0.97$) & $-0.04$ ($-0.04$, $-0.03$) & $-0.94$ ($-0.95$, $-0.92$) \\
\bottomrule
\end{tabular}
\end{table*}

\end{document}